\documentclass{dukecei}
\usepackage[T1]{fontenc}
\usepackage{microtype}
\usepackage{placeins}
\usepackage{graphicx}
\usepackage{array}
\usepackage{multirow}
\usepackage{booktabs}
\usepackage{longtable}
\usepackage{amsmath,amssymb,amsthm}
\usepackage{xspace}
\usepackage{listings}
\usepackage{url}

\definecolor{citecolor}{HTML}{0071BC}
\definecolor{linkcolor}{HTML}{0071BC}
\definecolor{npgred}{HTML}{E64B35}
\definecolor{npgteal}{HTML}{00A087}
\definecolor{npgnavy}{HTML}{3C5488}
\hypersetup{citecolor=citecolor,linkcolor=linkcolor,urlcolor=citecolor}

\newcommand{\method}{ROLM\xspace}
\newif\ifdraft \drafttrue

\newcommand{\bad}[1]{\textcolor{npgred}{#1}}
\newcommand{\sig}[1]{#1\rlap{$^{\downarrow}$}}
\newcolumntype{x}[1]{>{\centering\arraybackslash}p{#1pt}}
\newlength\savewidth
\newcommand\shline{\noalign{\global\savewidth\arrayrulewidth\global\arrayrulewidth 1pt}\hline\noalign{\global\arrayrulewidth\savewidth}}
\newcommand{\tablestyle}[2]{\setlength{\tabcolsep}{#1}\renewcommand{\arraystretch}{#2}\centering\footnotesize}
\newcommand{\D}{\mathcal{D}}
\newcommand{\N}{\mathcal{N}}

\title{Read Once, Loop Many: \\Fast Long-Context Decoding for Looped Language Models}
\author{
    Zhixu Du$^{1}$\footnote{Correspondence E-mail: zhixu.du@duke.edu},
    Yuhan Cheng$^{1}$,
    Hancheng Ye$^{1}$,
    Dongting Li$^{1}$,
    Mingyuan Ma$^{1}$,
    Hai Helen Li$^{1}$,
    Yiran Chen$^{1}$\\[1em]
    \normalsize $^{1}$Department of Electrical and Computer Engineering, Duke University, Durham, NC, USA
}
\hypersetup{
  pdftitle={Read Once, Loop Many: Fast Long-Context Decoding for Looped Language Models},
  pdfauthor={Zhixu Du, Yuhan Cheng, Hancheng Ye, Dongting Li, Mingyuan Ma, Hai Helen Li, Yiran Chen},
  pdfkeywords={looped language models, long context, attention, KV cache, efficient inference}
}
\begin{document}
\maketitle
\thispagestyle{firstpagestyle}

\begin{abstract}
Looped language models reuse one block of layers many times per token, and every loop reads the whole key-value (K/V) cache again.
At a 4K context, a model with 32 loops reads 11\,GB to generate one token, and with 64 concurrent requests these reads take 82\% of a decode step.
The cached keys and values do not change between loops, so one read could serve them all.
Reusing an early read as it is, however, loses 12 of 62 points on RULER, a long-context benchmark.
We find that what the context says can be reused across loops, as long as the weight of each part follows the query.
We propose \method (Read Once, Loop Many), which treats chunks of the context as the experts of a mixture-of-experts layer.
In 3 of 32 loops all experts run, which is enough because the query of a token changes little after the first loops.
The other loops run the router, one dot product per chunk, and the single expert that the router trusts most.
\method needs no training and no calibration.
In vLLM, it cuts the memory traffic of attention to 15\% and makes decode steps 3.3$\times$ faster on Huginn, and 1.7$\times$ faster on Dory2.0-4B at 128K context. The gain grows with the context and the number of loops.
On the same cache, FlashLoop and WISE, two published methods for looped models, take twice as long per step at comparable accuracy.
Across four model families and six benchmarks, \method stays within one point of the accuracy of exact attention, and no difference is significant.
\end{abstract}

\section{Introduction}
\label{sec:intro}

\begin{figure}[t]
\centering
\includegraphics[width=0.47\linewidth]{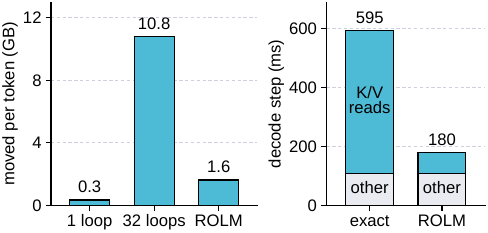}
\caption{Re-reading the cache is the cost of looped decoding. Left: bytes that the attention of Huginn moves to generate one token at a 4K context. Right: time of one decode step with 64 requests at 3.7K context on an A100. Exact attention spends 82\% of the step on K/V reads. \method keeps all 32 loops and moves 15\% of the bytes.}
\label{fig:cost}
\end{figure}

Looped language models run one block of layers many times for every token~\citep{dehghani2019universal,saunshi2025reasoning,geiping2025scaling}.
They buy depth with compute instead of parameters, and the idea has reached released models.
Huginn runs its block 32 times per token~\citep{geiping2025scaling}, recurrent versions of OLMo-2 and Llama-3.2 run theirs 4 to 32 times~\citep{mcleish2026teaching}, and Dory2.0 lets each request choose between 1 and 4 loops~\citep{ladhak2026one,nvidia2026dory}.
At inference, this depth is paid for in memory traffic.
Every loop attends to the context, so every loop reads the whole key-value (K/V) cache again.
At a 4K context, Huginn reads 11\,GB of keys and values to generate one token.
With 64 concurrent requests, these reads take 82\% of a decode step (Figure~\ref{fig:cost}), and the share grows with the context and the batch.

These reads look redundant.
While a token loops, the keys and values of all earlier tokens stay fixed, and only the query changes, so one read could serve every loop.
Diffusion language models already reuse the output of an early read in this way between denoising steps~\citep{chen2026flashblock}.
In looped models, this rule, which we call frozen reuse, breaks long-context tasks: the accuracy of Huginn on the RULER benchmark falls from 61.7\% to 49.3\%.
Existing methods protect accuracy with more reads.
On Huginn, FlashLoop re-reads between 76\% and 10\% of the keys at each later loop~\citep{yang2027flashloop}, and WISE runs 12 full loops before it restricts attention to a working set~\citep{wan2026attention}.
Reuse across loops is either cheap and inaccurate, or accurate and expensive.

\begin{figure*}[t]
\centering
\includegraphics[width=\linewidth]{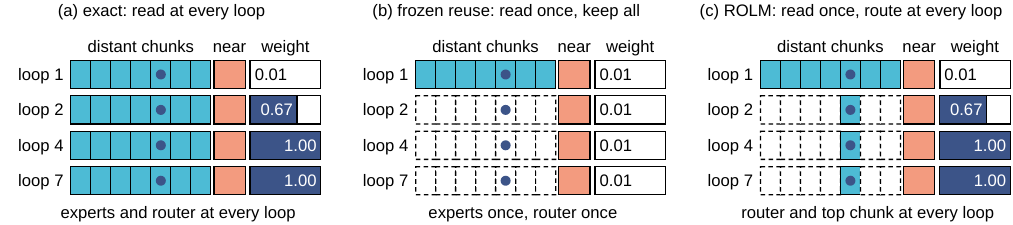}
\caption{The idea. Rows are loops of one token, and filled boxes are cache entries that a loop reads. Every method reads the near tokens at every loop. The dot marks the chunk with the needle, the number that the model has to find, and the bar shows its weight in one head of Huginn at the last digit (measured). (a) Exact attention reads everything at every loop. The head looks at the wrong chunk at loop 1 and moves to the needle afterwards. (b) Frozen reuse keeps what it stored at loop 1 and never reaches the needle. (c) \method keeps the outputs, updates the weights at every loop, and reads only the top chunk again. Its weights match exact attention to 0.001.}
\label{fig:idea}
\end{figure*}

We find that the repair is cheap once attention is seen as a mixture of experts (MoE).
Cut the context into chunks.
The attention output is a mixture of what each chunk says, and the weights of the mixture come from a softmax over one number per chunk.
The chunks are the experts, and this softmax is the router.
Reading the cache runs the experts, which is expensive, and the router is cheap.
As the query moves from loop to loop, the router is the part that has to follow.
In one head of Huginn, the chunk with the answer receives 1\% of the attention at loop 1 and 99.9\% at loop 4 (Figure~\ref{fig:idea}), while its content changes by 4\%.
\emph{The old content is safe to reuse, as long as its weight is fresh.}
With an old weight, the model starts to write the right number and then loses it, as in 8746543 for 8746014.

We propose \method (Read Once, Loop Many).
One read of the context serves many loops, because it stores the output of every chunk.
The loops that follow update the weight of each chunk with one dot product. They read only the most recent tokens and the top chunk, the one with the largest weight.
\method needs no training and no calibration, and the error of each attention output has a proven bound.
An MoE model saves compute because its router decides which experts run~\citep{shazeer2017outrageously,fedus2022switch}.
\method saves reads in the same way: the router runs at every loop, with only its top expert.

Few reads are enough because the query settles.
On Huginn, the error of a read does not grow with its age, and it is smaller the later the read is made.
With 32 loops, \method therefore reads the context three times: at the first loop, after a quarter, and after half of the loops.

We implement \method in vLLM~\citep{kwon2023efficient} with two fused GPU kernels.
On Huginn with 64 requests, a decode step drops from 595 to 180\,ms, 3.3$\times$ faster: attention moves 15\% of the bytes and takes 15\% of the time.
On the same cache and at comparable accuracy, FlashLoop and WISE move more than three times the bytes, and a step takes twice as long.
The gain grows with the number of loops, to 3.9$\times$ at 64, and with the context, to 4.4$\times$ at 32K tokens on Llama-3.2.
On Dory2.0-4B, which runs 4 loops, decoding at 128K context is 1.7$\times$ faster.
Across four model families with 4 to 32 loops and six benchmarks, \method stays within one point of the accuracy of exact attention, and no difference is significant.
The number of loops can then be chosen for accuracy instead of speed: some tasks need the full depth and others do not (Section~\ref{sec:prior}).

In summary, we show that repeated K/V reads take most of the time of looped decoding at long context, and that attention over chunks splits into experts that run rarely and a router that runs at every loop.
We turn this view into a method with a proven error bound, build it into vLLM, and test accuracy on four model families and speed on three.

\section{Every Loop Reads the Whole Cache}
\label{sec:problem}

\paragraph{Looped decoding.}
A looped model applies a block of $L$ layers $R$ times to each token, between a few layers that run once.
At loop $r$, every attention head forms a query $q_r\in\mathbb{R}^d$ from the current state of the token and attends to the keys and values of all earlier tokens.
We study the layout in which all loops share one K/V cache: each layer keeps one key and one value per token, written by the last loop of that token.
Dory2.0 supports this layout as last-loop caching~\citep{nvidia2026dory}.
On Huginn, OLMo-2, and Llama-3.2 its accuracy is within noise of a separate cache per loop (Appendix~\ref{app:cache}), and it needs $1/R$ of the memory.
With a shared cache, the keys and values that a token attends to are identical in all of its loops.

\paragraph{The cost of reading again.}
Generating one token at context length $N$ reads $R\,L\,N$ keys and as many values per head.
For Huginn, with 32 loops, 4 looped layers, and 55 heads of dimension 96 in 16-bit precision, this is 10.8\,GB at $N=4{,}000$.
Each element is used by a single query, about one floating-point operation per byte, so the time of these reads is set by memory bandwidth and not by compute~\citep{williams2009roofline}.
On an A100 with 64 requests, the reads take 54\% of a decode step at 1K context, 71\% at 2K, and 82\% at 3.7K, which is 488 of 595\,ms.
Everything else, including all feed-forward layers, takes 107\,ms.

\paragraph{The loops ask nearly the same question.}
The query of a token moves quickly in the first loops and then settles.
On Huginn, it moves by 19\% of its length between loops 5 and 8, and by less than 2\% between loops 13 and 20.
The later loops therefore read the same 338\,MB of cache again and again for almost the same answer.
The loops still matter: with 10 instead of 32, Huginn loses 30 points on variable tracking (Section~\ref{sec:prior}).

\section{Read Once, Route at Every Loop}
\label{sec:method}

\subsection{What Goes Stale}
\label{sec:why}

We split the keys that a query attends to into the near tokens $\N$ and the distant context $\D$.
The near tokens are the first 4, which act as attention sinks~\citep{xiao2024efficient}, and the most recent 60.
The distant context is everything in between, and we cut it into $G$ chunks $\D_1,\dots,\D_G$ of consecutive tokens.
For a set $S$ of keys, define its log-mass, the logarithm of its summed exponential scores, which sets its weight, and its output as
\begin{align}
\ell_S(q) &= \log\sum_{j\in S}\exp\!\big(q^\top k_j/\sqrt d\,\big), \label{eq:mass}\\
o_S(q) &= \sum_{j\in S}\exp\!\big(q^\top k_j/\sqrt d-\ell_S(q)\big)\,v_j. \label{eq:out}
\end{align}
Attention over all keys is a mixture of these outputs,
\begin{align}
o(q) &= \textstyle\sum_b\pi_b(q)\,o_{\D_b}(q) + \pi_\N(q)\,o_\N(q), \label{eq:mix}\\
(\pi_1,..,\pi_G,\pi_\N) &= \mathrm{softmax}(\ell_{\D_1},..,\ell_{\D_G},\ell_\N). \label{eq:weight}
\end{align}
This is the form of a mixture-of-experts layer.
Each chunk is an expert that contributes its output, and a router weighs the experts.
Running the experts means reading all distant keys and values.
Running the router takes $G+1$ numbers.
The near tokens are few, so $o_\N$ and $\ell_\N$ can be computed exactly at every loop.

\begin{figure*}[t]
\centering
\includegraphics[width=\linewidth]{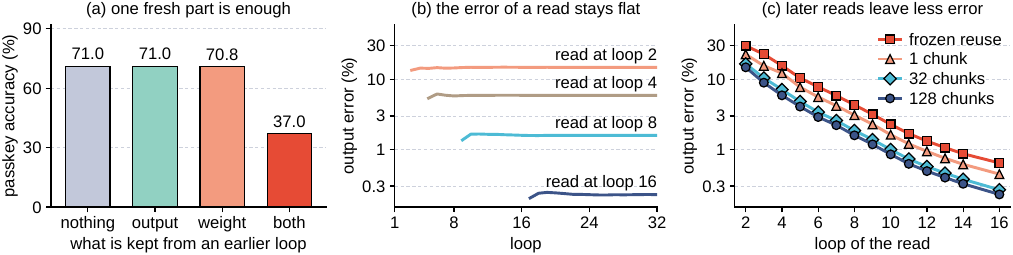}
\caption{What goes stale, and when a read is worth its cost (Huginn, all 500 passkey prompts, all looped layers and heads). (a) Accuracy when the output, the weight, or both are kept from an earlier read and the rest is computed exactly (one chunk, reads at loops 1, 2, 3, and 19). (b) Relative error of the attention output after a read at loop 2, 4, 8, or 16, with 128 chunks. (c) The level at which this error stays, by the loop of the read. All panels: 256 near tokens, top chunk not read again. (b), (c): measured under exact attention.}
\label{fig:stale}
\end{figure*}

Frozen reuse computes the outputs and the weights of the distant context at one loop with query $q_0$ and keeps both.
Both go stale when the query moves.
To separate them, we refresh one of the two at every loop and keep the other from an earlier read ($G=1$, reads at loops 1, 2, 3, and 19, Figure~\ref{fig:stale}a).
With the output kept and the weight exact, Huginn finds 71.0\% of the passkeys hidden in long prompts, as with exact attention.
With the weight kept and the output exact, it finds 70.8\%.
With both kept, it finds 37.0\%.
Refreshing either one repairs the answer. The output needs a full read, while the weight can be corrected from stored values.

\subsection{A First-Order Router}
\label{sec:correct}

At a read, \method runs all experts with the query $q_0$ of that loop and stores the output $o_{\D_b}(q_0)$ and the log-mass $\ell_{\D_b}(q_0)$ of every chunk.
In the loops that follow, it runs the router.
The gradient of a log-mass has a closed form,
\begin{equation}
g_b = \nabla\ell_{\D_b}(q_0) = \frac{1}{\sqrt d}\sum_{j\in\D_b}p_j\,k_j, \label{eq:grad}
\end{equation}
where $p_j=\exp(q_0^\top k_j/\sqrt d-\ell_{\D_b}(q_0))$ is the attention of $q_0$ within the chunk.
The pass that computes $o_{\D_b}(q_0)$ already has $p_j$ and $k_j$ at hand, so $g_b$ costs one more weighted sum and no extra read.
In later loops, \method uses
\begin{equation}
\hat\ell_b(q)=\ell_{\D_b}(q_0)+g_b^\top(q-q_0) \label{eq:lse1}
\end{equation}
in place of $\ell_{\D_b}(q)$, one dot product per chunk.
The chunk with the largest $\hat\ell_b$ is then read again, so its output and log-mass are exact.
This is top-1 routing: the expert that matters most runs at every loop, and all others contribute the output of their last run.
\method returns the mixture of Equation~\ref{eq:mix} with these outputs and weights, and Algorithm~\ref{alg:method} gives the complete method.

\begin{algorithm}[t]
\caption{\method for one attention head, PyTorch style}
\label{alg:method}
\begin{lstlisting}
# q: query at this loop; near, far: cache ranges
# far is cut into G chunks; state: kept across loops
def attend(q, K, V, loop):
  Kf, Vf = (x[far].view(G, -1, d) for x in (K, V))
  if loop in READS:             # run all experts
    s = Kf @ q / sqrt(d)                # [G, n]
    p = softmax(s, 1)[:, None]          # [G, 1, n]
    out = (p @ Vf)[:, 0]
    g   = (p @ Kf)[:, 0] / sqrt(d)
    state = q, logsumexp(s, 1), out, g
  q0, l0, out, g = state
  l_far = l0 + g @ (q - q0)     # router: every loop
  b, out = l_far.argmax(), out.clone()
  out[b], l_far[b] = attention(q, Kf[b], Vf[b])
  o_near, l_near = attention(q, K[near], V[near])
  w = softmax(cat([l_far, l_near]), 0)
  return w[:G] @ out + w[G] * o_near
\end{lstlisting}
\end{algorithm}

\paragraph{Why stored outputs are enough.}
When the query moves by $\Delta=q-q_0$, the score of key $j$ changes by $\delta_j=k_j^\top\Delta/\sqrt d$.
A change that the keys of a chunk share cancels in the softmax of Equation~\ref{eq:out}, so the output of the chunk does not see it.
It changes only the weight, and Equation~\ref{eq:lse1} corrects for it, $g_b^\top\Delta=\sum_j p_j\delta_j$.
What is left out depends only on how unevenly the scores move inside a chunk.

\begin{proposition}
\label{prop:bound}
Let $\rho_b=\max_{j\in\D_b}\delta_j-\min_{j\in\D_b}\delta_j$, let $\rho$ be the largest $\rho_b$ among the chunks that are not read again, let $V=\max_{i,j}\|v_i-v_j\|$, and let $\hat o(q)$ be the output of \method.
Then for every query $q$ and every chunk $b$,
\begin{align*}
0\;\le\;\ell_{\D_b}(q)-\hat\ell_b(q)&\;\le\;\rho_b^2/8,\\
\|o(q)-\hat o(q)\|&\;\le\;\big(\tanh(\rho/4)+\tanh(\rho^2/32)\big)\,V.
\end{align*}
\end{proposition}

The proof is in Appendix~\ref{app:proof}.
The error of a log-mass is at most quadratic in $\rho_b$, the spread of the score changes inside one chunk, and the chunk that is read again adds no error of its own.
Splitting a chunk never increases the largest spread over all chunks, and with one key per chunk the method is exact attention.
On Huginn, a read at loop 8 leaves an output error of 4.3\% in all later loops with frozen reuse, 3.1\% with one chunk, 1.9\% with 32, and 1.6\% with 128 (Figure~\ref{fig:stale}c).
We use $G=128$, about 30 tokens per chunk at 4K context.
A read then stores 3\% of the size of the cache on Huginn, and 13\% on Llama-3.2, where four query heads share each key but each stores its own outputs.

\subsection{Three Reads Are Enough}
\label{sec:schedule}

How often does the context have to be read?
The answer follows from how fast the query of a token settles, which we measure on Huginn.
That looped models approach a fixed point is known~\citep{geiping2025scaling,huang2026towards,li2026flyingstart}, and it decides where a read is worth its cost.
The error after a read depends on the loop of the read and not on the time since then (Figure~\ref{fig:stale}b).
A read at loop 2 leaves an output error of 15\% in all loops that follow, a read at loop 4 leaves 5.9\%, a read at loop 8 leaves 1.6\%, and a read at loop 16 leaves 0.2\%.
Up to loop 12, a read made one loop later leaves 27\% to 28\% less error, with frozen reuse and with any number of chunks (Figure~\ref{fig:stale}c).
An early read is therefore never good enough for the late loops, and a read after the query has settled is wasted.

\method reads at the first loop, after a quarter, and after half of the loops, so at loops 1, 8, and 16 for $R=32$.
Between two reads, the token keeps looping on the stored outputs and its query settles, so the next read removes most of the error that is left.
Running all of Huginn this way, one read leaves an error of 17\% in the final hidden state, two reads 3.5\%, three reads 2.2\%, and four 1.9\%, while rounding in 16-bit arithmetic alone causes 1.1\% (Table~\ref{tab:abl}).

The number of reads sets the cost.
For 32 loops at $N=4{,}000$, attention moves 15\% of the bytes that exact attention moves: 9\% for the three reads, 2\% for the near tokens and the top chunks, and 4\% for the stored outputs and gradients.
For the 4 loops of Dory2.0 we read once, at the first loop. A second read would raise the time of a step at 128K context from 53 to 66\,ms.

\subsection{Two Kernels}
\label{sec:kernels}

Fewer reads become a faster engine only if the remaining work runs in few GPU kernels.
We write two in Triton~\citep{tillet2019triton}.
The read kernel passes once over the distant keys and values and returns the output, log-mass, and gradient of every chunk.
With 128 chunks, it takes 1.05$\times$ the time of a full FlashAttention read of the same context on Huginn (Table~\ref{tab:kernels}).
The router kernel updates the chunk weights, reads the top chunk and the near tokens, and mixes the outputs.
At 3.8K context, it takes 0.08$\times$ the time of a full read on Huginn and 0.2$\times$ on Llama-3.2.

Both kernels read the paged cache of vLLM directly, share each key-value read among the query heads of a group, and run inside compiled CUDA graphs.
When a batch mixes prompt processing and decoding, prompt tokens keep the stock attention and decode tokens use \method.
Nothing is stored between tokens, and the scheduler does not change.

\section{Experiments}
\label{sec:exp}

\begin{table*}[t]
\caption{Accuracy (\%) on four families of looped models (128 chunks, 64 near tokens). Frozen reuse and \method read everything at the same loops. $^\downarrow$ marks a significant drop from exact attention (paired tests, $p<0.05$). Traffic: bytes that attention moves with \method at 4K context (128K for Dory2.0), in \% of exact attention (on GSM8K: Table~\ref{tab:grid}). LongB., LB v2: LongBench, LongBench v2.}
\label{tab:main}
\vskip 0.08in
\centering
{\tablestyle{1.9pt}{1.12}
\begin{tabular}{lx{23.4}x{23.4}x{23.4}x{23.4}x{23.4}x{23.4}x{23.4}x{23.4}x{23.4}x{23.4}x{23.4}x{23.4}x{23.4}x{23.4}x{23.4}}
\shline
 & \multicolumn{5}{c}{Huginn-0125, 32 loops} & \multicolumn{4}{c}{Llama-3.2, 32 loops} & \multicolumn{4}{c}{OLMo-2, GSM8K by loops} & \multicolumn{2}{c}{Dory2.0-4B} \\
\cmidrule(lr){2-6}\cmidrule(lr){7-10}\cmidrule(lr){11-14}\cmidrule(lr){15-16}
{\scriptsize method} & {\scriptsize GSM8K} & {\scriptsize Hotpot} & {\scriptsize LongB.} & {\scriptsize RULER} & {\scriptsize passkey} & {\scriptsize GSM8K} & {\scriptsize LongB.} & {\scriptsize RULER} & {\scriptsize passkey} & {\scriptsize 4} & {\scriptsize 8} & {\scriptsize 16} & {\scriptsize 32} & {\scriptsize GSM8K} & {\scriptsize LB v2} \\
\hline
exact attention & 20.1 & 44.5 & 22.1 & 61.7 & 70.4 & 47.8 & 14.8 & 37.6 & 97.8 & 39.0 & 43.3 & 44.0 & 47.7 & 90.3 & 37.2 \\
frozen reuse & \sig{11.9} & \sig{44.1} & \sig{20.3} & \sig{49.3} & 69.8 & 46.5 & 14.8 & \sig{34.9} & 97.4 & 39.5 & 43.0 & 43.8 & 46.4 & \sig{87.9} & 38.8 \\
\method & 19.8 & 44.4 & 21.9 & 61.5 & 70.4 & 48.7 & 14.8 & 37.7 & 97.8 & 39.9 & 43.1 & 44.0 & 48.1 & 89.9 & 37.4 \\
\hline
change, frozen & $-$8.2 & $-$0.4 & $-$1.8 & $-$12.4 & $-$0.6 & $-$1.4 & 0.0 & $-$2.8 & $-$0.4 & +0.5 & $-$0.3 & $-$0.2 & $-$1.3 & $-$2.4 & +1.6 \\
change, \method & $-$0.3 & $-$0.1 & $-$0.2 & $-$0.1 & 0.0 & +0.9 & 0.0 & +0.1 & 0.0 & +0.9 & $-$0.2 & $-$0.1 & +0.5 & $-$0.4 & +0.2 \\
\hline
reads at loops & \multicolumn{5}{c}{1, 8, 16} & \multicolumn{4}{c}{1, 8, 16} & {\scriptsize 1, 2} & {\scriptsize 1, 2, 4} & {\scriptsize 1, 4, 8} & {\scriptsize 1, 8, 16} & \multicolumn{2}{c}{1} \\
traffic (\%) & \multicolumn{5}{c}{15} & \multicolumn{4}{c}{28} & 54 & 43 & 24 & 15 & \multicolumn{2}{c}{27} \\
\shline
\end{tabular}}
\vskip -0.05in
\end{table*}

\subsection{Setup}
\label{sec:setup}

\paragraph{Models.}
We evaluate four families of looped models.
Huginn-0125 has 3.5B parameters and runs a 4-layer block 32 times~\citep{geiping2025scaling}.
Recurrent-OLMo-2 and Recurrent-Llama-3.2 add loops to 1B-class pretrained models through continued training~\citep{grattafiori2024llama,olmo2025olmo,mcleish2026teaching}. The OLMo-2 versions run 4, 8, 16, or 32 loops, and the Llama-3.2 version runs 32.
Dory2.0-4B mixes attention with linear recurrent layers, runs up to 4 loops, and accepts up to 256K tokens~\citep{ladhak2026one,nvidia2026dory}.
Huginn and OLMo-2 use multi-head attention, the other two grouped-query attention~\citep{ainslie2023gqa}.

\paragraph{Benchmarks.}
We use GSM8K~\citep[1,319 problems;][]{cobbe2021training}, HotpotQA~\citep[F1 on 7,405 questions with distractors;][]{yang2018hotpotqa}, eight English tasks of LongBench-E~\citep[2,174 examples;][]{bai2024longbench}, RULER at 4K~\citep[13 tasks, 6,500 examples;][]{hsieh2024ruler}, passkey retrieval~\citep[500 prompts of 3.8K tokens;][]{mohtashami2023landmark}, and, for Dory2.0, LongBench v2 at up to 128K tokens~\citep[503 questions;][]{bai2025longbench}.
LongBench prompts are shortened in the middle to 3,500 tokens to fit the 4K limit of Huginn (Appendix~\ref{app:longbench}).
We use full test sets and greedy decoding.

\paragraph{Settings.}
\method uses 128 chunks and 64 near tokens for all models and benchmarks.
It reads at the first loop, after a quarter, and after half of the loops, and on Dory2.0, to save time (Section~\ref{sec:schedule}), at the first loop alone.
We chose these settings on separate prompts, generated with the RULER code and a different seed, by weighing the divergence from exact attention against the cost of a step (Section~\ref{sec:ablation}).

\paragraph{System.}
We use vLLM 0.14.1 on one A100-80GB with 64 concurrent requests, 16-bit weights, and compiled CUDA graphs.
Exact attention uses the FlashAttention kernels of vLLM~\citep{dao2022flashattention,dao2024flashattention}.
Timings come from an otherwise idle GPU, and repeated runs agree within 1\%.
We report the decode step as the median time between two tokens of a request. Dory2.0 runs in the vLLM branch of its authors and is timed with 16 requests of random tokens.

\paragraph{Baselines.}
Frozen reuse is \method without the router: the same reads, near tokens, and kernels, but outputs and weights both stay as they were at the last read, and no chunk is read again.
This is the rule of FlashBlock for diffusion language models~\citep{chen2026flashblock}.
We also run exact attention with 10 loops, which takes about the step time of \method with 32 loops, and StreamingLLM~\citep{xiao2024efficient}, which here reads everything in four loops and then only the first 4 and the last 256 tokens.
In both, the prompt is processed with all 32 loops, so that every method decodes from the same cache.
WISE and FlashLoop run in our engine with their published settings for Huginn. Their released kernels serve one request at a time, so we wrote batched ones, tuned like ours. All methods read the same 16-bit cache, without the 4-bit compression of FlashLoop, which would speed up every method (Appendix~\ref{app:kernels}).

\paragraph{Comparison.}
On Huginn, every prompt is processed once and in one piece, and all methods decode from the same cache in the same batch (WISE and FlashLoop in a second pass).
We compare with exact attention example by example, with the exact McNemar test for right-or-wrong tasks~\citep{mcnemar1947note} and the Wilcoxon signed-rank test for graded tasks~\citep{wilcoxon1945individual} (Appendix~\ref{app:grid}).

\subsection{Accuracy Is Kept Across Four Model Families}
\label{sec:acc}

\begin{figure*}[t]
\centering
\includegraphics[width=\linewidth]{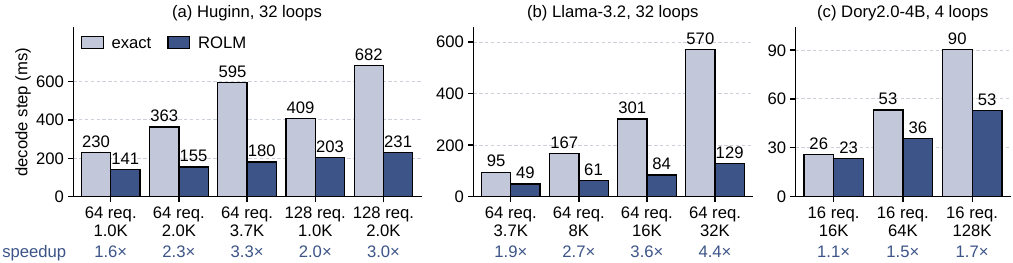}
\caption{Time of one decode step in vLLM on an idle A100, by number of requests and context length. (a) Huginn, which accepts up to 4K tokens. (b) Llama-3.2 with 32 loops on longer contexts. (c) Dory2.0-4B with one read per token.}
\label{fig:speed}
\end{figure*}

\method stays within one point of exact attention in every cell of Table~\ref{tab:main}, and none of its changes is significant. Its largest loss is 0.4 points.
On the 13 tasks of RULER, Huginn reaches 61.5\% with \method and 61.7\% with exact attention, while frozen reuse loses 12.4 points.

The router matters even for short prompts.
On GSM8K, whose prompts hold about 700 tokens, frozen reuse solves 11.9\% of the problems with Huginn, against 20.1\% for exact attention and 19.8\% for \method.
It also falls behind \method by 2.3 points ($p=0.004$) on Llama-3.2, by 1.7 points ($p=0.01$) on OLMo-2 with 32 loops, and by 2.0 points ($p<0.001$) on Dory2.0.
On Huginn, \method writes the same text as exact attention for 71\% of the problems, and two runs of exact attention with different batching agree on 66\%.
Prompts this short save little or nothing (Table~\ref{tab:grid}), so GSM8K tests accuracy.

\begin{table*}[t]
\caption{RULER by task (accuracy in \%, 500 examples per task). 1 to 3 are variants of a task. All reuse methods read the distant context at loops 1, 8, and 16. Traffic as in Table~\ref{tab:main}. \bad{Red} marks a task that falls more than 5 points below exact attention, and $^\downarrow$ a significant drop of the average. VT: variable tracking. CWE and FWE: common and frequent words.}
\label{tab:ruler}
\vskip 0.08in
\centering
{\tablestyle{1.8pt}{1.12}
\begin{tabular}{lx{20}x{23.3}x{23.3}x{23.3}x{23.3}x{23.3}x{23.3}x{23.3}x{23.3}x{23.3}x{23.3}x{23.3}x{23.3}x{23.3}x{23.3}}
\shline
 & & \multicolumn{3}{c}{one needle} & \multicolumn{3}{c}{multi-key} & \multicolumn{2}{c}{multi-} & & & & \multicolumn{2}{c}{QA} & \\
\cmidrule(lr){3-5}\cmidrule(lr){6-8}\cmidrule(lr){9-10}\cmidrule(lr){14-15}
method & {\scriptsize traffic} & 1 & 2 & 3 & 1 & 2 & 3 & value & query & VT & CWE & FWE & 1 & 2 & all \\
\hline
exact, Huginn & 100 & 100.0 & 97.0 & 98.2 & 84.0 & 44.8 & 27.0 & 70.7 & 72.0 & 44.5 & 40.7 & 32.2 & 53.0 & 37.8 & 61.7 \\
exact, 10 loops & 31 & 100.0 & 96.2 & 98.2 & 84.2 & \bad{34.6} & 24.2 & 73.3 & 72.0 & 44.6 & 43.3 & 32.6 & 53.6 & 37.8 & \sig{61.1} \\
frozen reuse & 11 & \bad{93.0} & \bad{83.0} & \bad{92.8} & \bad{72.8} & \bad{29.8} & \bad{10.8} & \bad{44.2} & \bad{52.9} & \bad{17.8} & \bad{25.5} & 30.2 & 51.0 & 37.0 & \sig{49.3} \\
\method, 1 chunk & 11 & 99.6 & 95.2 & 97.8 & 84.4 & \bad{30.4} & 22.8 & 71.2 & 69.7 & 48.2 & 38.0 & 31.1 & 53.8 & 37.8 & \sig{60.0} \\
\method, no top chunk & 14 & 99.6 & 96.0 & 98.2 & 83.6 & 44.4 & 26.6 & 70.6 & 71.9 & 44.4 & 41.8 & 31.1 & 52.8 & 37.8 & 61.4 \\
\method & 15 & 100.0 & 97.0 & 98.0 & 84.4 & 44.8 & 27.2 & 69.9 & 71.8 & 44.2 & 40.7 & 31.4 & 53.0 & 37.6 & 61.5 \\
\hline
exact, Llama-3.2 & 100 & 99.4 & 92.2 & 32.2 & 50.0 & 9.4 & 1.6 & 31.2 & 27.3 & 39.2 & 8.3 & 36.1 & 42.4 & 20.2 & 37.6 \\
frozen reuse & 11 & 99.2 & 91.8 & 30.8 & 45.6 & 6.2 & 0.2 & \bad{23.4} & 22.5 & \bad{31.7} & 8.6 & 32.1 & 40.0 & 21.2 & \sig{34.9} \\
\method, 1 chunk & 11 & 99.2 & 92.2 & 31.8 & 49.8 & 9.8 & 1.6 & 30.7 & 26.9 & 40.0 & 8.7 & 36.9 & 42.8 & 20.4 & 37.7 \\
\method & 28 & 99.4 & 92.2 & 32.4 & 49.8 & 9.4 & 1.8 & 30.6 & 27.3 & 39.5 & 8.8 & 36.4 & 42.8 & 20.0 & 37.7 \\
\shline
\end{tabular}}
\vskip -0.11in
\end{table*}

Table~\ref{tab:ruler} shows the effect of long contexts by task.
On Huginn, the tasks with many near-identical needles (multi-key 2 and 3) separate the methods: attention has to move from one part of the distant context to another, and a single chunk has one weight for all of it.
On multi-key 2, \method and exact attention both reach 44.8\%, one chunk 30.4\%, and frozen reuse 29.8\%.
Frozen reuse falls more than 5 points below exact attention on 10 of the 13 tasks. The largest loss of \method on any task is 0.8 points (frequent words, $p=0.002$, or 0.07 after correction, Appendix~\ref{app:grid}).
Figure~\ref{fig:examples} shows the typical failure: frozen reuse finds the needle and loses it again after a few digits.

With Llama-3.2, \method stays within 0.7 points of exact attention on all 13 tasks, while frozen reuse loses between 7 and 8 points on multi-value needles and on variable tracking.
On LongBench v2 at up to 128K tokens, \method gives the same answer as exact attention, word for word, on 96\% of the questions, and frozen reuse on 80\%.
On LongBench (Table~\ref{tab:longbench}), \method changes no task by more than 0.6 points on either model, while frozen reuse loses 6 points on both summarization tasks with Huginn.

\begin{figure}[t]
\centering
{\tablestyle{5pt}{1.12}
\begin{tabular}{llll}
\shline
needle & exact & frozen reuse & \method \\
\hline
5479144 & 5479144 & 547\bad{144} & 5479144 \\
4524499 & 4524499 & 45244\bad{44} & 4524499 \\
8746014 & 8746014 & 8746\bad{543} & 8746014 \\
2368710 & 2368710 & 236\bad{54321} & 2368710 \\
8942330 & 8942330 & 894\bad{321} & 8942330 \\
\shline
\end{tabular}}
\caption{What the failure of frozen reuse looks like. Answers of Huginn on the first single-needle task of RULER, with reads at loops 1, 8, and 16. Digits from the first mistake on are red. Frozen reuse loses 35 of the 500 answers that exact attention gets right, and 34 of them start with the correct digit. \method loses none.}
\label{fig:examples}
\end{figure}

\subsection{Decode Steps Are 3.3 Times Faster}
\label{sec:speed}

Figure~\ref{fig:speed} shows the time of a decode step.
The gain follows the share of time that goes into K/V reads, so it grows with the context and with the number of requests.
With 64 requests at 3.7K context, a step of Huginn takes 595\,ms with exact attention and 180\,ms with \method, with all 32 loops in place.
Llama-3.2 also runs 32 loops and accepts longer prompts than Huginn, and its speedup keeps growing with the context, from 1.9$\times$ at 3.7K to 4.4$\times$ at 32K, where a step drops from 570 to 129\,ms.
At 8K, \method and exact attention both find 80.4\% of the 500 passkeys. At 16K and 32K, where this checkpoint no longer retrieves with exact attention, we compare time alone.
On Dory2.0, one read per token cuts a step at 128K context from 90 to 53\,ms.

With prompt processing included, which \method leaves unchanged, and 256 new tokens per request, throughput rises 1.6$\times$ on Huginn, from 61.2 to 98.8 tokens per second (Table~\ref{tab:cost}), and 1.3$\times$ to 1.4$\times$ on Llama-3.2.
Shorter prompt processing~\citep{qin2026loopexit} would add to this gain.

\paragraph{Loops become cheap.}
With exact attention, every additional loop adds 18.0\,ms to a step of Huginn with 64 requests.
With \method, it adds 3.7\,ms, so thinking longer about a long context becomes five times cheaper.
The speedup therefore grows with the number of loops: 2.0$\times$ with 10, 2.5$\times$ with 16, 3.3$\times$ with 32, and 3.9$\times$ with 64 (with 16 and 64 loops, we measure time alone).

\subsection{Fewer Loops or Fewer Keys}
\label{sec:prior}

\begin{table}[t]
\caption{Ways to save K/V reads on Huginn: traffic (\% of exact attention), time of a decode step (ms, 64 requests at 3.7K context), and accuracy (\%). WISE and FlashLoop use their published settings on the same 16-bit cache, and FlashLoop also 20\% of the keys. Needle and multi average the three one-needle and the three multi-key tasks of RULER. $^\downarrow$ as in Table~\ref{tab:main} (LongB., RULER).}
\label{tab:prior}
\vskip 0.08in
\centering
{\tablestyle{1.7pt}{1.12}
\begin{tabular}{lx{21}x{20}x{23}x{22}x{22}x{24}}
\shline
{\scriptsize method} & {\scriptsize traffic} & {\scriptsize step} & {\scriptsize LongB.} & {\scriptsize needle} & {\scriptsize multi} & {\scriptsize RULER} \\
\hline
exact attention & 100 & 595 & 22.1 & 98.4 & 51.9 & 61.7 \\
\hline
StreamingLLM & 18 & 195 & \sig{16.4} & 5.3 & 3.8 & \sig{9.3} \\
WISE & 52 & 362 & 22.3 & 98.3 & 52.9 & 62.2 \\
FlashLoop & 50 & 363 & 22.1 & 98.3 & 51.8 & \sig{61.4} \\
FlashLoop, 20\% & 30 & 253 & 22.1 & 98.3 & 51.2 & \sig{61.0} \\
exact, 10 loops & 31 & 199 & \sig{21.8} & 98.1 & 47.7 & \sig{61.1} \\
\hline
frozen reuse & 11 & 156 & \sig{20.3} & 89.6 & 37.8 & \sig{49.3} \\
\method, 1 chunk & 11 & 156 & \sig{21.5} & 97.5 & 45.9 & \sig{60.0} \\
\method, no top chunk & 14 & 173 & 22.0 & 97.9 & 51.5 & 61.4 \\
\method & 15 & 180 & 21.9 & 98.3 & 52.1 & 61.5 \\
\shline
\end{tabular}}
\vskip -0.05in
\end{table}
The time of a step can also be cut by running fewer loops or by reading fewer keys (Table~\ref{tab:prior}).

\paragraph{Fewer loops.}
On Huginn, a step of exact attention with 10 loops takes 199\,ms, 10\% longer than 32 loops with \method.
On RULER, the 10 loops lose 0.5 points on average ($p=0.048$) and 10.2 on multi-key 2, where \method loses nothing, and their next-token distribution diverges twelve times as much from that of the full model (Table~\ref{tab:abl}).
With 10 loops for the prompt as well, the loss grows to 2.9 points on RULER and 3.6 on HotpotQA (both $p<10^{-9}$). On variable tracking, where the model has to follow a chain of assignments, accuracy falls from 44.5\% to 14.9\%.
Other tasks do not need the depth: with 10 loops, Huginn solves 20.6\% of GSM8K, against 20.1\% with 32, and finds 99.8\% of the passkeys, against 70.4\% (Table~\ref{tab:loops}).

\method leaves this choice open, because it makes every loop cheap.
With 10 loops on Huginn, it takes 99\,ms per step instead of 199 and reaches 58.7\% on RULER, against 58.8\% with exact attention.
On Llama-3.2, whose scores hold with 10 loops, 10 exact loops are faster than 32 loops with \method up to 8K context (Table~\ref{tab:timing}). At 32K they take 194\,ms, against 129\,ms for 32 loops with \method and 87\,ms for 10.
On Dory2.0 at 128K, the 4 loops of \method take 53\,ms, as long as 2 exact loops (54\,ms).

\paragraph{Fewer keys.}
At comparable accuracy on RULER (62.2\% and 61.4\%, against 61.5\% for \method), a step of WISE and of FlashLoop takes twice as long: 362 and 363\,ms, against 180 (Table~\ref{tab:prior}).
WISE reads everything in its first 12 loops and, after that, the key blocks that hold 95\% of the attention at loop 12.
It moves 3.4 times the bytes of \method, and it changes the model: it gains 3.3 points on common words and loses 2.6 on variable tracking (both $p<0.001$), and 69\% of its answers on RULER are word for word those of exact attention (\method: 84\%, FlashLoop: 88\%).

FlashLoop re-reads the keys with the largest attention. The rest of the output and the total weight of these keys stay as they were, so this weight goes stale like those in Section~\ref{sec:why}.
With 20\% of the keys, a step still takes 253\,ms, 1.4 times as long, and accuracy on RULER falls to 0.5 points below \method ($p=0.001$).
On LongBench, the three methods score between 21.9 and 22.3, against 22.1 for exact attention.
Dropping the distant context after the first loops, as in StreamingLLM, loses most of the retrieval accuracy.

\subsection{Ablations}
\label{sec:ablation}

\begin{table}[t]
\caption{What each choice buys on Huginn. Each row changes one choice of \method and gives the distance to exact attention over 1,958 tokens of development prompts (five hard RULER tasks): Kullback-Leibler (KL) divergence of the next-token distribution ($\times10^{-3}$, $\pm$ standard error) and relative error of the final hidden state (\%). Lower is better. First row: 16-bit rounding alone.}
\label{tab:abl}
\vskip 0.08in
\centering
{\tablestyle{3pt}{1.12}
\begin{tabular}{lx{26}x{50}x{24}}
\shline
setting & traffic & KL & error \\
\hline
exact attention, our kernels & 100 & 0.06\,{\scriptsize$\pm$\,0.00} & 1.1 \\
\method & 15 & 0.37\,{\scriptsize$\pm$\,0.05} & 2.2 \\
\hline
top chunk, but no router & 15 & 50\,{\scriptsize$\pm$\,6} & 13.5 \\
router, but no top chunk & 14 & 0.72\,{\scriptsize$\pm$\,0.13} & 2.6 \\
neither (frozen reuse) & 11 & 46\,{\scriptsize$\pm$\,5} & 19.0 \\
\hline
1 chunk, no top chunk & 11 & 7.80\,{\scriptsize$\pm$\,1.28} & 4.7 \\
32 chunks & 14 & 0.42\,{\scriptsize$\pm$\,0.07} & 2.1 \\
256 chunks & 18 & 0.24\,{\scriptsize$\pm$\,0.03} & 2.1 \\
\hline
read at loop 1 & 9 & 147\,{\scriptsize$\pm$\,17} & 16.7 \\
read at loops 1, 8 & 12 & 2.69\,{\scriptsize$\pm$\,0.72} & 3.5 \\
read at loops 1, 6, 12, 18 & 18 & 0.16\,{\scriptsize$\pm$\,0.01} & 1.9 \\
\hline
exact, 10 loops & 31 & 4.39\,{\scriptsize$\pm$\,0.53} & 7.3 \\
\shline
\end{tabular}}
\vskip -0.05in
\end{table}

We compare design choices by the Kullback-Leibler (KL) divergence of the next-token distribution from exact attention, in units of $10^{-3}$, on development prompts (Table~\ref{tab:abl}).

\paragraph{The router.}
The router makes the difference, and reading the top chunk again cannot replace it.
With the top chunk read again but all other weights frozen, the divergence is 50, no better than the 46 of frozen reuse, against 0.37 with the router. With the router and no top chunk it is 0.72.
Reading the top chunk again, 30 more keys per loop, halves it.

\paragraph{Number of chunks.}
Without the top chunk, the divergence is 7.8 with one chunk and 0.72 with 128.
With it, 32 chunks give 0.42, 128 give 0.37, and 256 give 0.24.
We use 128, because the stored outputs of 256 chunks raise the memory traffic from 15\% to 18\%.

\paragraph{Loops that read.}
One read leaves a divergence of 147, two reads 2.7, three reads 0.37, and four reads 0.16.
The number of reads trades speed for accuracy, and most of the gain comes with the first three.
Reads that come too early raise it: at loops 1, 2, and 18, the divergence is 1.4 (Table~\ref{tab:ablfull}).

\section{Related Work}
\label{sec:related}

\paragraph{Looped models and their inference.}
Sharing layers across depth goes back to Universal Transformers~\citep{dehghani2019universal}, ALBERT~\citep{lan2020albert}, and deep equilibrium models~\citep{bai2019deep}, and recent work studies the expressive power of loops~\citep{giannou2023looped,yang2024looped,saunshi2025reasoning}, trains looped language models at scale~\citep{geiping2025scaling,zhu2025scaling,mcleish2026teaching,ladhak2026one}, and examines how their states settle~\citep{huang2026towards,zhu2026loops}. \citet{le2026looped} survey the field.

One line of work lowers the number of loops per token or per prompt~\citep{graves2016adaptive,elbayad2020depth,schuster2022confident,raposo2024mixture,bae2025mixture,li2026flyingstart,zhao2026swiftloop,qin2026loopexit,du2026not}.
Another overlaps the loops of consecutive tokens through self-speculation~\citep{geiping2025efficient,ha2026wavefront,cho2026loopspec,fu2026loopcache}.
A third shrinks the cache, by compressing it across loops~\citep{oneill2026looped,zhou2026loopkv,zhang2026sinkloop,ding2026loopdas} or by training the loops to share one~\citep{conchello2026memory,monea2026surprising,licakova2026architectures,leng2026looping,prairie2026benice} or to read compact latents~\citep{chen2026hybrid,zheng2026breaking}.
\method makes the single loop cheaper without training, so it can be combined with fewer loops, self-speculation, and any cache that the loops share.
Closest to our work are FlashLoop~\citep{yang2027flashloop} and WISE~\citep{wan2026attention} (Section~\ref{sec:prior}).
\method keeps the output of every chunk, lets the weights follow the query, and needs no scoring pass.

\paragraph{Long context with fewer K/V reads.}
In models without loops, each token reads the cache once per layer, and methods make this read smaller.
They keep a window and a few sink tokens~\citep{xiao2024efficient}, evict or select keys~\citep{zhang2023h2o,li2024snapkv,tang2024quest,chen2025magicpig,desai2026lease}, give only some heads the full context~\citep{xiao2025duoattention}, share keys among heads~\citep{shazeer2019fast,ainslie2023gqa}, or quantize the cache~\citep{liu2024kivi}.
Sparse attention over chunks of the context, trained with a router that picks the chunks to read, uses the same analogy to MoE models~\citep{lu2025moba,yuan2025native,hu2026every}.
These methods shrink one read. \method removes repeated reads, and the two can be combined.

\paragraph{Approximating and reusing attention.}
Kernel methods expand the softmax around zero~\citep{katharopoulos2020transformers,choromanski2021rethinking}, and local expansions around a reference query summarize groups of keys for cache compression, eviction, or sparse video attention~\citep{ying2026moma,li2026momentkv,li2026pisa,liu2026glanceattn}.
We use the same algebra with another reference: not a calibrated or average query, but the token's own query from an earlier loop, whose movement shrinks from loop to loop. The gain is a read that later loops skip.
Diffusion models reuse features between denoising steps as they are~\citep{ma2024deepcache,zhao2025real,liu2025timestep} or extrapolate them over time~\citep{liu2025reusing}. \method does not extrapolate: the current query is known at every loop, so the router is evaluated where it is needed.
Closest in form, FlashBlock keeps the distant attention output of a diffusion language model and its softmax normalizer, and reuses both unchanged over several steps~\citep{chen2026flashblock}.

\section{Conclusion and Discussion}
\label{sec:conclusion}

\method makes looped decoding fast at long context.
It treats chunks of the context as experts and reads all of them in a few early loops. The other loops update their weights and read the top chunk.
On four families of looped models it stays within one point of the accuracy of exact attention, while decode steps become 3.3$\times$ faster on Huginn and 1.7$\times$ faster on Dory2.0. On the same cache, published methods that select keys take twice as long per step at comparable accuracy.
An additional loop costs a fifth of what it costs with exact attention, so models can think longer over long inputs.
\method applies to models whose loops share one K/V cache, a layout that needs $1/R$ of the memory (Appendix~\ref{app:cache}), and can be combined with methods that make this cache smaller.

Most loops do not need to read the whole context again. It is enough to decide again how much each part of it matters.
Attention usually combines these two roles, fetching information and weighing it, and models that are trained with loops in mind could build the split into the architecture, with a few loops that read and many that route.
Loops are also not the only place where a slowly moving query meets fixed keys: a text-to-image diffusion model reads the same prompt at every denoising step, and a router over stored outputs could serve there as well.

\section*{Impact Statement}
This paper presents work whose goal is to make the inference of language models more efficient. Lower memory traffic reduces the energy and hardware needed to serve a given model. We see no societal consequences beyond those of language models in general.

\section*{AI Disclosure Statement}
We used a generative AI assistant (Claude, Anthropic) to write and run experiment code, to analyze results, to search the literature, and to draft and edit the manuscript. The authors directed the research, reviewed the code, the results, and the references, and take full responsibility for the content.

\bibliography{refs}
\bibliographystyle{abbrvnat}

\newpage
\appendix
\onecolumn
\section*{\Large Appendix}
\noindent
\begin{tabular}{@{}ll@{\hspace{3em}}ll@{}}
\ref{app:cache} & \hyperref[app:cache]{One Cache for All Loops} & \ref{app:kernels} & \hyperref[app:kernels]{Kernels, Cost of a Step, and Baselines} \\
\ref{app:proof} & \hyperref[app:proof]{Proof of Proposition~\ref*{prop:bound}} & \ref{app:longbench} & \hyperref[app:longbench]{Protocols and Results by Task} \\
\ref{app:first} & \hyperref[app:first]{Correcting the Output as Well} & \ref{app:abl} & \hyperref[app:abl]{Full Ablation} \\
 & & \ref{app:grid} & \hyperref[app:grid]{All Runs} \\
\end{tabular}

\section{One Cache for All Loops}
\label{app:cache}
\begin{table}[h]
\caption{One cache per loop against one cache shared by all loops, with exact attention (accuracy in \%). Lost and gained count examples that change when the cache is shared; $p$ is from the exact McNemar test.}
\label{tab:cache}
\vskip 0.08in
\centering
{\tablestyle{5pt}{1.1}
\begin{tabular}{llx{40}x{50}x{50}x{60}x{40}}
\shline
model & benchmark & examples & per loop & shared & lost / gained & $p$ \\
\shline
Huginn-0125 & HotpotQA (exact match) & 7,405 & 33.9 & 34.0 & 42 / 51 & 0.41 \\
Huginn-0125 & passkey retrieval & 500 & 71.0 & 70.4 & 13 / 10 & 0.68 \\
OLMo-2, 32 loops & GSM8K & 1,319 & 47.4 & 48.1 & 19 / 28 & 0.24 \\
Llama-3.2, 32 loops & GSM8K & 1,319 & 48.4 & 47.8 & 26 / 18 & 0.29 \\
Llama-3.2, 32 loops & passkey retrieval & 500 & 98.2 & 97.8 & 2 / 0 & 0.50 \\
\shline
\end{tabular}}
\end{table}
All experiments outside this section, including those with exact attention, store one key and one value per token and looped layer.
Each loop overwrites the entry of its token, so later tokens see the state of the last loop.
Table~\ref{tab:cache} compares this layout with a separate cache for each loop under exact attention.
The differences are within noise on all three models, for reasoning and for retrieval (at most 0.7 points, smallest $p=0.24$), and the shared layout needs $1/R$ of the memory for the looped layers.
For Dory2.0, the authors report that accuracy with last-loop caching stays close to the per-loop cache~\citep{nvidia2026dory}.
Ouro~\citep{zhu2025scaling} loses accuracy when its loops share the last cache~\citep{zhou2026loopkv}, so \method does not cover it.

\section{Proof of Proposition~\ref{prop:bound}}
\label{app:proof}
\paragraph{Weights.}
Fix a chunk $b$ and let $p_j$ be the attention of $q_0$ within it, so that $\ell_{\D_b}(q)=\ell_{\D_b}(q_0)+\log\sum_j p_j e^{\delta_j}$ and $\hat\ell_b(q)=\ell_{\D_b}(q_0)+\bar\delta$ with $\bar\delta=\sum_j p_j\delta_j=g_b^\top\Delta$.
The difference is
\begin{equation*}
\ell_{\D_b}(q)-\hat\ell_b(q)=\log\sum_{j\in\D_b}p_j\,e^{\delta_j-\bar\delta}.
\end{equation*}
It is the log-moment of a variable with mean zero that lives in an interval of length $\rho_b$.
Jensen's inequality gives the lower bound, and Hoeffding's lemma gives the upper bound $\rho_b^2/8$.

\paragraph{A tilted distribution.}
Let $p$ be a distribution and $p'_j=p_j r_j$ with $r_j=e^{\epsilon_j}/\sum_i p_i e^{\epsilon_i}$, where all $\epsilon_j$ lie in an interval of length $\eta$.
All $r_j$ lie in an interval $[A,Ae^\eta]$ with $A\le1\le Ae^\eta$, and $\sum_j p_j r_j=1$.
The total variation distance between $p'$ and $p$ is $\sum_j p_j\max(r_j-1,0)$.
This is convex in the values $r_j$, so for a given mean it is largest when every $r_j$ sits at an end of the interval, which gives
\begin{equation}
\mathrm{TV}(p',p)\;\le\;\frac{(1-A)(Ae^\eta-1)}{A(e^\eta-1)}\;\le\;\frac{e^{\eta/2}-1}{e^{\eta/2}+1}=\tanh(\eta/4), \label{eq:tilt}
\end{equation}
where the second step maximizes over $A$ at $A=e^{-\eta/2}$.

\paragraph{Output.}
Write $\hat\pi$ for the weights of \method and $o_b^0$ for the output of chunk $b$ that it uses, which is $o_{\D_b}(q_0)$, or $o_{\D_b}(q)$ for the chunk that is read again. Then
\begin{equation*}
o(q)-\hat o(q)=\sum_b\pi_b\,\big(o_{\D_b}(q)-o_b^0\big)+\Big(\sum_b(\pi_b-\hat\pi_b)\,o_b^0+(\pi_\N-\hat\pi_\N)\,o_\N(q)\Big).
\end{equation*}
In the first sum, the attention of $q$ within chunk $b$ is the attention of $q_0$ tilted by $\epsilon_j=\delta_j$, so by Equation~\ref{eq:tilt} each difference is at most $\tanh(\rho_b/4)\,V$. It is zero for the chunk that is read again, and the weights $\pi_b$ add up to at most one.
In the second term, $\pi$ is $\hat\pi$ tilted by the errors of the log-masses, which lie in $[0,\rho^2/8]$ for the stored chunks and are zero for the near set and for the chunk that is read again.
Its norm is at most $\mathrm{TV}(\pi,\hat\pi)\,V\le\tanh(\rho^2/32)\,V$, because all $o_b^0$ and $o_\N(q)$ are averages of values.

Two groups of keys with equal scores and values inside each group attain the bound of Equation~\ref{eq:tilt} for every $\eta$, and the bound on the weights in the limit of small $\rho_b$.
We checked all inequalities numerically on 200,000 random cases.
\hfill$\square$

\section{Correcting the Output as Well}
\label{app:first}
The output of a chunk also has a first-order expansion.
For a single chunk, its Jacobian at $q_0$ is $\frac{1}{\sqrt d}\big(\mathbb{E}_p[vk^\top]-\mathbb{E}_p[v]\,\mathbb{E}_p[k]^\top\big)$, a $d\times d$ matrix per head that a read can accumulate.
We compared this full first-order method with \method for one chunk in a separate implementation on Hugging Face Transformers (Table~\ref{tab:first}).
This implementation samples the initial state of the loops at random, so its numbers are comparable only within the table.
At the schedules 4:4 and 4:16 the two methods match each other and exact attention, and the full expansion also matches exact attention at 2:16.
Our best kernel for its read takes 4.2$\times$ the time of an exact read.
Chunks reach the same goal at the cost of a normal read: the covariance between values and keys is largely the covariance between the chunks, and the router accounts for that part exactly.

\begin{table}[h]
\caption{\method with one chunk against full first-order reuse on passkey retrieval (Huginn, 500 prompts, Hugging Face implementation, one paired set of runs). The schedule $a{:}k$ runs $a$ exact loops and then reads at one loop out of every $k$. Lost and gained count examples relative to exact attention.}
\label{tab:first}
\vskip 0.08in
\centering
{\tablestyle{5pt}{1.1}
\begin{tabular}{llx{42}x{60}x{52}}
\shline
method & schedule & accuracy & lost / gained & $p$ \\
\hline
exact & & 63.0 & & \\
\hline
frozen reuse & 4:4 & 54.4 & 46 / 3 & $7\times10^{-11}$ \\
frozen reuse & 4:16 & 66.6 & 2 / 20 & $1\times10^{-4}$ \\
\hline
\method, 1 chunk & 4:4 & 62.8 & 1 / 0 & 1 \\
\method, 1 chunk & 4:16 & 62.8 & 2 / 1 & 1 \\
\method, 1 chunk & 4:32 & 60.2 & 15 / 1 & $5\times10^{-4}$ \\
\method, 1 chunk & 1:16 & 61.8 & 6 / 0 & 0.03 \\
\hline
full first order & 4:4 & 63.0 & 0 / 0 & 1 \\
full first order & 4:16 & 62.8 & 1 / 0 & 1 \\
full first order & 2:16 & 63.0 & 1 / 1 & 1 \\
\shline
\end{tabular}}
\end{table}

\section{Kernels, Cost of a Step, and Baselines}
\label{app:kernels}
Table~\ref{tab:kernels} lists the GPU time of the two kernels.
The read kernel runs one program per request, key-value head, and group of neighboring chunks.
The rows of its matrix products are pairs of a query head and a chunk: a key enters the row of its own chunk with its softmax weight and every other row with weight zero.
One pass therefore produces the outputs, log-masses, and gradients of all chunks, and each key and value is loaded once.
Scores and weighted sums use tensor-core products over tiles of 64 keys.
The router kernel runs one program per request and key-value head.
It reads the 64 near tokens, evaluates Equation~\ref{eq:lse1} for every chunk, reads the top chunk of each query head, and writes the mixed output.
In a unit test on random caches, the output differs from FlashAttention by a relative error of about $2\times10^{-3}$ when every loop reads, the rounding level of 16-bit attention.
In the engine, the same setting leaves a divergence of $0.06\times10^{-3}$ in the next-token distribution of Huginn, the first row of Table~\ref{tab:abl}.

\begin{table}[h]
\caption{GPU time of the two kernels relative to a full FlashAttention read of the same cache, on an idle A100 with 64 near tokens. Huginn: 32 requests, 55 heads, 3.8K context. Llama-3.2: 64 requests, 32 query heads and 8 key-value heads, 3.8K context. Dory2.0: 16 requests, 24 query heads and 8 key-value heads, 64K context.}
\label{tab:kernels}
\vskip 0.08in
\centering
{\tablestyle{5pt}{1.12}
\begin{tabular}{lx{60}x{60}x{60}}
\shline
kernel & Huginn & Llama-3.2 & Dory2.0-4B \\
\hline
full FlashAttention read (ms) & 1.77 & 0.35 & 2.55 \\
\hline
read, 1 chunk & 0.91$\times$ & 0.89$\times$ & 1.42$\times$ \\
read, 32 chunks & 1.01$\times$ & 1.00$\times$ & 1.08$\times$ \\
read, 128 chunks & 1.05$\times$ & 1.14$\times$ & 1.00$\times$ \\
router with the top chunk, 128 chunks & 0.08$\times$ & 0.19$\times$ & 0.10$\times$ \\
router without the top chunk & 0.06$\times$ & 0.16$\times$ & 0.01$\times$ \\
\shline
\end{tabular}}
\vskip -0.05in
\end{table}

\paragraph{Memory traffic.}
We count the bytes that the attention of the looped layers moves for one generated token.
Exact attention reads the keys and values of all $N$ tokens in each of $R$ loops.
\method reads them in $m$ loops. In the other loops it reads the near tokens and one top chunk per query head.
In every loop it also reads what it stored: per query head an output and a gradient for each chunk, together the size of one key and value, and the query of the read.
A read writes these values once.
Query heads that share keys, as in grouped-query attention, store their own outputs and gradients, so this part weighs more on Llama-3.2 (4 query heads per key-value head) and Dory2.0 (3) than on Huginn and OLMo-2 (1).
On GSM8K it outweighs the savings on these two models (103\% and 119\%, Table~\ref{tab:grid}).
For WISE and FlashLoop, we count the keys and values that they read.

\paragraph{Cost of a step.}
A decode step is a sum of kernel calls.
With $m$ reads, it takes
\begin{equation*}
T = t_0 + R\,t_\text{ff}+L\,\big(m\,t_\text{read}+R\,t_\text{router}\big),
\end{equation*}
where $t_0$ is the time outside the loops, $t_\text{ff}$ the time of a loop outside attention, and $t_\text{read}$ and $t_\text{router}$ are the times of the two kernels.
With exact attention, the bracket is $R\,t_\text{full}$, the time of a full FlashAttention read in every loop.
The share of K/V reads in Section~\ref{sec:problem} is the time of one such read, measured alone, times the 128 reads of a step.
Everything else takes 107\,ms, so \method spends 73 of its 180\,ms on attention, 15\% of the 488\,ms of exact attention.

\paragraph{Timing.}
The vLLM branch of Dory2.0 offers two execution modes, and we time exact attention in the faster one.
Table~\ref{tab:timing} lists the step times of Figure~\ref{fig:speed} and those with fewer loops, and Table~\ref{tab:cost} adds throughput for variants on Huginn.
Two further settings are quoted in the text: \method with 10 loops on Llama-3.2 at 32K context (87\,ms), and \method with two reads on Dory2.0 (24.7, 43.5, and 66.0\,ms at 16K, 64K, and 128K).
The step of frozen reuse in Table~\ref{tab:prior} is that of \method with one chunk, which runs the same kernels.

\paragraph{Fewer loops.}
Table~\ref{tab:loops} compares 32 loops with 10 loops. How much depth a task needs differs between tasks, and \method matches exact attention at both depths.

\begin{table}[h]
\caption{Accuracy (\%) with 32 loops and with 10 loops for the prompt and for new tokens. The last two columns are $p$-values of paired sign tests: exact attention with 32 against 10 loops, and exact attention against \method at 10 loops (reads at loops 1, 3, and 5).}
\label{tab:loops}
\vskip 0.08in
\centering
{\tablestyle{4pt}{1.12}
\begin{tabular}{llx{40}x{40}x{40}x{40}x{55}x{45}}
\shline
 & & \multicolumn{2}{c}{32 loops} & \multicolumn{2}{c}{10 loops} & 32 against & \method \\
\cmidrule(lr){3-4}\cmidrule(lr){5-6}
model & benchmark & exact & \method & exact & \method & 10 loops & at 10 \\
\hline
Huginn-0125 & GSM8K & 20.1 & 19.8 & 20.6 & 20.1 & 0.68 & 0.44 \\
 & RULER & 61.7 & 61.5 & 58.8 & 58.7 & $8\times10^{-11}$ & 0.57 \\
 & HotpotQA & 44.5 & 44.4 & 40.9 & -- & $1\times10^{-15}$ & -- \\
 & passkey & 70.4 & 70.4 & 99.8 & 99.8 & $4\times10^{-43}$ & 1.00 \\
Llama-3.2 & GSM8K & 47.8 & 48.7 & 47.5 & 47.4 & 0.60 & 1.00 \\
 & RULER & 37.6 & 37.7 & 37.2 & 37.2 & 0.12 & 0.36 \\
OLMo-2, 32 loops & GSM8K & 47.7 & 48.1 & 47.9 & -- & 0.78 & -- \\
\shline
\end{tabular}}
\vskip -0.05in
\end{table}

\paragraph{Published baselines.}
We implement the rules of WISE and FlashLoop in our engine and check them on random caches.
With a constant budget of 20\% of the keys, the outputs of FlashLoop differ from the released code by less than 0.1\%, and the key blocks that WISE selects are identical.
The schedule that FlashLoop publishes for Huginn, from 76\% to 10\% of the keys, follows the paper, and we check it against a reference implementation of our own.
FlashLoop has two more parts, which we leave out: sparse updates of the prompt tokens, which shorten prompt processing, and a 4-bit cache, which shortens every read and would do the same for \method.
Both methods process prompts exactly, use the shared cache, and decode together in a second prompt pass.
This second pass changes little: on RULER, WISE gives the same answer as exact attention from the first pass on 69.0\% of the prompts, and the same answer as FlashLoop from its own pass on 69.4\%.
The traffic of FlashLoop is fixed by its schedule. That of WISE depends on the prompt, and we measure it on 3,400 of the RULER prompts, 940 of the LongBench prompts, and all passkey prompts.
Compared directly, WISE scores above \method by 0.7 points on RULER ($p<10^{-4}$) and by 0.4 points on LongBench ($p=0.003$), and FlashLoop at its published setting does not differ from \method on either ($p=0.41$ and $p=0.65$).
Both move more than three times the bytes of \method.
Exact attention that decodes with 10 loops after a prompt pass with 32 scores 0.4 points below \method on RULER ($p=0.17$; multi-key 2: 10.2 points, $p<10^{-10}$) and 0.2 points below on LongBench ($p=0.06$).

\paragraph{Time of the baselines.}
For timing, WISE and FlashLoop run as fused kernels that read the paged cache directly, like ours, and they choose their keys during the last full read, without a second pass or a sort.
A later loop then costs about as much as the bytes that it reads: 0.20$\times$ the time of a full FlashAttention read for the 23\% of the keys that WISE keeps, and between 0.72$\times$ and 0.11$\times$ for FlashLoop, from 76\% to 10\% of the keys, plus 0.08$\times$ to choose them.
In the engine, both reach 71.0\% on passkey retrieval with these kernels, against 70.4\% in the accuracy runs ($p=0.68$).
Both gain more here than their papers report for Huginn: the attention of WISE is 1.9$\times$ faster than exact attention, against 1.36$\times$ at 4K context in the paper, and the step of FlashLoop 1.6$\times$, against an overall speedup of 1.52$\times$ with all of its parts.

\begin{table}[h]
\caption{Time of one decode step (ms) on an idle A100. Fewer loops: exact attention with 10 loops, or with 2 on Dory2.0 (--: not timed). Repeated runs agree within 1\%.}
\label{tab:timing}
\vskip 0.08in
\centering
{\tablestyle{4pt}{1.12}
\begin{tabular}{lx{45}x{45}x{45}x{45}x{45}x{55}}
\shline
model & requests & context & exact & \method & speedup & fewer loops \\
\hline
Huginn, 32 loops & 32 & 3.7K & 319 & 127 & 2.51$\times$ & -- \\
 & 64 & 1.0K & 230 & 141 & 1.63$\times$ & -- \\
 & 64 & 2.0K & 363 & 155 & 2.34$\times$ & -- \\
 & 64 & 3.7K & 595 & 180 & 3.30$\times$ & 199 \\
 & 128 & 1.0K & 409 & 203 & 2.02$\times$ & -- \\
 & 128 & 2.0K & 682 & 231 & 2.95$\times$ & -- \\
\hline
Llama-3.2, 32 loops & 64 & 3.7K & 94.8 & 49.4 & 1.92$\times$ & 32.7 \\
 & 64 & 8K & 167 & 61.5 & 2.71$\times$ & 57.1 \\
 & 64 & 16K & 301 & 84.3 & 3.58$\times$ & -- \\
 & 64 & 32K & 570 & 129 & 4.42$\times$ & 194 \\
\hline
Dory2.0-4B, 4 loops & 16 & 16K & 25.7 & 23.4 & 1.10$\times$ & 17.0 \\
 & 16 & 64K & 53.1 & 35.6 & 1.49$\times$ & 34.0 \\
 & 16 & 128K & 90.1 & 52.7 & 1.71$\times$ & 54.4 \\
\shline
\end{tabular}}
\vskip -0.05in
\end{table}

\begin{table}[h]
\caption{Step time (ms) and throughput of variants on Huginn, 64 requests at 3.7K context. The step is the median time between two tokens, and traffic is in \% of exact attention with 32 loops. Tokens per second cover the whole run, with prompt processing and 256 generated tokens per request. The first run with 10 loops processes the prompt with all 32 loops, like its accuracy runs. The runs with 16 and 64 loops use that number for the prompt as well.}
\label{tab:cost}
\vskip 0.08in
\centering
{\tablestyle{4pt}{1.12}
\begin{tabular}{lx{28}x{28}x{34}x{40}}
\shline
setting & loops & traffic & step & tokens/s \\
\hline
exact attention & 32 & 100 & 595 & 61.2 \\
exact attention & 10 & 31 & 199 & 95.3 \\
exact attention, also for the prompt & 10 & 31 & 199 & 183.1 \\
\method, also for the prompt & 10 & 11 & 99 & 251.3 \\
\method & 32 & 15 & 180 & 98.8 \\
\method, no top chunk & 32 & 14 & 173 & 100.0 \\
\method, 256 near tokens & 32 & 19 & 197 & 96.1 \\
\method, 1 chunk & 32 & 11 & 156 & 102.6 \\
\hline
StreamingLLM & 32 & 18 & 195 & 96.7 \\
WISE & 32 & 52 & 362 & 77.6 \\
FlashLoop & 32 & 50 & 363 & 77.3 \\
FlashLoop, 20\% & 32 & 30 & 253 & 88.9 \\
\hline
exact attention & 16 & 50 & 306 & 118.6 \\
\method & 16 & 12 & 121 & 176.9 \\
exact attention & 64 & 200 & 1,171 & 31.1 \\
\method & 64 & 21 & 299 & 52.5 \\
\shline
\end{tabular}}
\vskip -0.05in
\end{table}

\section{Protocols and Results by Task}
\label{app:longbench}
\paragraph{LongBench.}
We use LongBench-E, the version of LongBench with evenly spread lengths, and its prompt templates.
A prompt of more than 3,500 tokens keeps its first and last 1,750 tokens, the rule of LongBench for models with a 4K limit, which affects 89\% of the 2,174 prompts.
Base models go on writing after the answer, so we score the first line of the output that is not empty, for every task except GovReport. LongBench itself does this for some of its tasks.
The same protocol applies to every method.
Table~\ref{tab:longbench} gives the results by task.

\paragraph{LongBench v2 and HotpotQA.}
For LongBench v2 we use the official prompt without a chain of thought.
A document of more than 128K tokens keeps its first and last 64K tokens, which affects 202 of the 503 questions, and the prompts hold 88K tokens on average.
On HotpotQA, Table~\ref{tab:cache} counts exact matches, and all other tables give the F1 score.

\paragraph{RULER.}
Table~\ref{tab:rulermore} adds the published baselines and the runs that also process the prompt with 10 loops to Table~\ref{tab:ruler}.

\begin{table}[h]
\caption{RULER by task on Huginn for the methods that Table~\ref{tab:ruler} leaves out (accuracy in \%, 500 examples per task, marks and names as there). Prompt too: the prompt is processed with 10 loops as well.}
\label{tab:rulermore}
\vskip 0.08in
\centering
{\tablestyle{1.8pt}{1.12}
\begin{tabular}{lx{22}x{21.5}x{21.5}x{21.5}x{21.5}x{21.5}x{21.5}x{21.5}x{21.5}x{21.5}x{21.5}x{21.5}x{21.5}x{21.5}x{21.5}}
\shline
 & & \multicolumn{3}{c}{one needle} & \multicolumn{3}{c}{multi-key} & \multicolumn{2}{c}{multi-} & & & & \multicolumn{2}{c}{QA} & \\
\cmidrule(lr){3-5}\cmidrule(lr){6-8}\cmidrule(lr){9-10}\cmidrule(lr){14-15}
method & {\scriptsize traffic} & 1 & 2 & 3 & 1 & 2 & 3 & value & query & VT & CWE & FWE & 1 & 2 & all \\
\hline
exact, Huginn & 100 & 100.0 & 97.0 & 98.2 & 84.0 & 44.8 & 27.0 & 70.7 & 72.0 & 44.5 & 40.7 & 32.2 & 53.0 & 37.8 & 61.7 \\
StreamingLLM & 18 & \bad{5.0} & \bad{6.0} & \bad{5.0} & \bad{6.6} & \bad{3.8} & \bad{1.0} & \bad{2.3} & \bad{3.8} & \bad{1.7} & \bad{4.2} & \bad{24.8} & \bad{31.4} & \bad{25.2} & \sig{9.3} \\
WISE & 52 & 100.0 & 97.4 & 97.6 & 85.0 & 45.2 & 28.4 & 72.0 & 74.0 & 41.8 & 44.0 & 32.5 & 52.8 & 38.0 & 62.2 \\
FlashLoop & 50 & 100.0 & 97.2 & 97.8 & 83.8 & 44.8 & 26.8 & 70.1 & 71.7 & 44.9 & 40.0 & 31.9 & 52.4 & 37.4 & \sig{61.4} \\
FlashLoop, 20\% & 30 & 100.0 & 97.2 & 97.6 & 83.4 & 43.4 & 26.8 & 69.2 & 69.9 & 43.9 & 40.3 & 31.4 & 52.0 & 37.8 & \sig{61.0} \\
\hline
exact, 10 loops, prompt too & 31 & 100.0 & 93.8 & 99.4 & 91.0 & 42.6 & \bad{17.2} & 65.7 & 71.1 & \bad{14.9} & 43.5 & 43.1 & 49.2 & 32.8 & \sig{58.8} \\
\method, 10 loops, prompt too & 11 & 100.0 & 94.0 & 99.4 & 91.0 & 41.6 & \bad{16.2} & 66.2 & 71.3 & \bad{13.9} & 44.9 & 42.3 & 49.6 & 32.8 & \sig{58.7} \\
\shline
\end{tabular}}
\vskip -0.05in
\end{table}

\begin{table}[h]
\caption{LongBench-E by task (official metrics, 2,174 examples, traffic in \% of exact attention). \bad{Red} marks a task that falls more than 5 points below exact attention, and $^\downarrow$ a significant drop of the average.}
\label{tab:longbench}
\vskip 0.08in
\centering
{\tablestyle{2pt}{1.12}
\begin{tabular}{lx{24}x{38}x{38}x{38}x{38}x{38}x{38}x{38}x{38}x{28}}
\shline
method & {\scriptsize traffic} & {\scriptsize HotpotQA} & {\scriptsize 2WikiMQA} & {\scriptsize MultiField} & {\scriptsize Qasper} & {\scriptsize GovReport} & {\scriptsize SAMSum} & {\scriptsize retrieval} & {\scriptsize count} & all \\
\hline
exact, Huginn & 100 & 25.3 & 21.1 & 35.4 & 25.6 & 27.0 & 38.5 & 4.0 & 0.0 & 22.1 \\
StreamingLLM & 18 & \bad{19.0} & 19.4 & \bad{25.9} & \bad{16.6} & \bad{14.3} & 34.4 & 1.3 & 0.0 & \sig{16.4} \\
WISE & 52 & 25.2 & 21.1 & 35.4 & 25.4 & 28.5 & 38.3 & 4.7 & 0.0 & 22.3 \\
FlashLoop & 50 & 25.6 & 20.8 & 35.4 & 25.5 & 27.3 & 38.5 & 4.0 & 0.0 & 22.1 \\
FlashLoop, 20\% & 30 & 25.4 & 20.7 & 35.3 & 25.5 & 27.5 & 38.5 & 3.7 & 0.0 & 22.1 \\
exact, 10 loops & 31 & 24.5 & 21.5 & 35.0 & 24.7 & 27.0 & 37.7 & 3.7 & 0.0 & \sig{21.8} \\
frozen reuse & 11 & 24.5 & 20.9 & 35.7 & 24.6 & \bad{20.9} & \bad{32.7} & 3.3 & 0.0 & \sig{20.3} \\
\method & 15 & 24.9 & 21.0 & 34.9 & 25.6 & 27.0 & 38.3 & 4.0 & 0.0 & 21.9 \\
\hline
exact, Llama-3.2 & 100 & 14.9 & 16.3 & 21.0 & 10.0 & 17.1 & 32.5 & 6.0 & 0.4 & 14.8 \\
frozen reuse & 11 & 15.1 & 16.2 & 21.3 & 9.6 & 16.6 & 33.0 & 6.0 & 0.4 & 14.8 \\
\method & 28 & 15.0 & 16.3 & 21.5 & 9.8 & 17.0 & 32.3 & 6.0 & 0.4 & 14.8 \\
\shline
\end{tabular}}
\vskip -0.05in
\end{table}

\section{Full Ablation}
\label{app:abl}
Table~\ref{tab:ablfull} lists all settings that we compared on development prompts.
The number of near tokens hardly matters: 64 and 256 give 0.37 and 0.35.
Reads at loops 1, 8, and 16 and at loops 1, 10, and 20 agree within the standard error (0.37 and 0.34), while reads at loops 1, 4, and 13 give 0.62 and at loops 1, 2, and 18 give 1.4.
Exact attention has to run between 14 and 20 loops to come as close as \method.

\begin{table}[h]
\caption{What each choice buys on Huginn. Each row changes one choice of \method and gives the distance to exact attention over 1,958 tokens of development prompts (five hard RULER tasks): Kullback-Leibler (KL) divergence of the next-token distribution ($\times10^{-3}$, $\pm$ standard error) and relative error of the final hidden state (\%). Lower is better. First row: 16-bit rounding alone.}
\label{tab:ablfull}
\vskip 0.08in
\centering
{\tablestyle{3pt}{1.12}
\begin{tabular}{lx{26}x{50}x{24}}
\shline
setting & traffic & KL & error \\
\hline
exact attention, our kernels & 100 & 0.06\,{\scriptsize$\pm$\,0.00} & 1.1 \\
\method & 15 & 0.37\,{\scriptsize$\pm$\,0.05} & 2.2 \\
\hline
top chunk, but no router & 15 & 50\,{\scriptsize$\pm$\,6} & 13.5 \\
router, but no top chunk & 14 & 0.72\,{\scriptsize$\pm$\,0.13} & 2.6 \\
neither (frozen reuse) & 11 & 46\,{\scriptsize$\pm$\,5} & 19.0 \\
neither, 256 near tokens & 15 & 34\,{\scriptsize$\pm$\,4} & 15.2 \\
\hline
1 chunk, no top chunk & 11 & 7.80\,{\scriptsize$\pm$\,1.28} & 4.7 \\
32 chunks & 14 & 0.42\,{\scriptsize$\pm$\,0.07} & 2.1 \\
64 chunks & 14 & 0.47\,{\scriptsize$\pm$\,0.07} & 2.3 \\
256 chunks & 18 & 0.24\,{\scriptsize$\pm$\,0.03} & 2.1 \\
top 2 chunks read again & 16 & 0.29\,{\scriptsize$\pm$\,0.04} & 2.1 \\
256 near tokens & 19 & 0.35\,{\scriptsize$\pm$\,0.06} & 2.0 \\
\hline
read at loop 1 & 9 & 147\,{\scriptsize$\pm$\,17} & 16.7 \\
read at loops 1, 8 & 12 & 2.69\,{\scriptsize$\pm$\,0.72} & 3.5 \\
read at loops 1, 2, 18 & 15 & 1.39\,{\scriptsize$\pm$\,0.42} & 2.8 \\
read at loops 1, 4, 13 & 15 & 0.62\,{\scriptsize$\pm$\,0.15} & 2.5 \\
read at loops 1, 10, 20 & 15 & 0.34\,{\scriptsize$\pm$\,0.06} & 2.2 \\
read at loops 1, 6, 12, 18 & 18 & 0.16\,{\scriptsize$\pm$\,0.01} & 1.9 \\
\hline
exact, 10 loops & 31 & 4.39\,{\scriptsize$\pm$\,0.53} & 7.3 \\
exact, 14 loops & 44 & 0.78\,{\scriptsize$\pm$\,0.12} & 3.0 \\
exact, 20 loops & 62 & 0.17\,{\scriptsize$\pm$\,0.02} & 1.9 \\
\shline
\end{tabular}}
\vskip -0.05in
\end{table}

\FloatBarrier
\section{All Runs}
\label{app:grid}
Table~\ref{tab:grid} lists every accuracy run with the final setting and its baselines.
Like the runs on Huginn, LongBench v2 on Dory2.0 and passkey retrieval at 8K on Llama-3.2 use one prompt pass for all methods. The other runs are separate, with the same engine settings.
RULER and LongBench together give 42 comparisons of \method with exact attention by task on Huginn and Llama-3.2, and no difference is larger than 0.8 points. Three have $p<0.05$: frequent words on Huginn ($-0.8$, $p=0.002$), and multi-value needles ($-0.7$, $p=0.04$) and common words ($+0.5$, $p=0.01$) on Llama-3.2. None is significant after a Bonferroni correction for 42 tests (smallest corrected $p=0.07$).
Traffic counts the bytes that the attention of the looped layers moves per generated token, as a percentage of exact attention, at the average context length of the benchmark (Appendix~\ref{app:kernels}).
On short prompts, the near tokens and the stored outputs weigh more.
Exact attention itself moves by up to 1.1 points between runs that batch the prompts differently (GSM8K on Huginn: 20.1\% and 19.0\%), so its score differs slightly between the tables and Figure~\ref{fig:stale}a.

{\footnotesize\setlength{\tabcolsep}{6pt}\renewcommand{\arraystretch}{1.02}
\begin{longtable}{lcccccc}
\caption{Every accuracy run with the final setting and its baselines, paired with exact attention. The interval is a paired 95\% bootstrap interval of the change (graded tasks). Lost / gained counts examples (right-or-wrong tasks). Same: answers that are identical to those of exact attention, word for word.}\label{tab:grid}\\
\shline
method & traffic (\%) & accuracy & change & interval or lost / gained & $p$ & same (\%) \\
\hline
\endfirsthead
\shline
method & traffic (\%) & accuracy & change & interval or lost / gained & $p$ & same (\%) \\
\hline
\endhead
\shline
\endfoot
\multicolumn{7}{l}{\emph{Huginn-0125, GSM8K: 1,319 examples, exact attention 20.09}} \\*
\quad frozen reuse & 17.2 & 11.90 & $-8.19$ & 161 / 53 & $7\times10^{-14}$ & 6 \\
\quad \method & 36.1 & 19.79 & $-0.30$ & 24 / 20 & 0.65 & 71 \\
\quad \method, no top chunk & 35.4 & 19.56 & $-0.53$ & 24 / 17 & 0.35 & 69 \\
\quad \method, 256 near tokens & 58.7 & 19.64 & $-0.45$ & 22 / 16 & 0.42 & 73 \\
\quad \method, 1 chunk & 17.2 & 18.80 & $-1.29$ & 39 / 22 & 0.04 & 53 \\
\quad exact, 10 loops & 31.2 & 19.33 & $-0.76$ & 82 / 72 & 0.47 & 19 \\
\quad StreamingLLM & 42.3 & 20.62 & $+0.53$ & 83 / 90 & 0.65 & 12 \\
\hline
\multicolumn{7}{l}{\emph{Huginn-0125, HotpotQA: 7,405 examples, exact attention 44.50}} \\*
\quad frozen reuse & 12.2 & 44.08 & $-0.42$ & $[-0.69,\,-0.14]$ & $2\times10^{-3}$ & 90 \\
\quad \method & 19.5 & 44.43 & $-0.07$ & $[-0.16,\,+0.02]$ & 0.13 & 99 \\
\quad \method, no top chunk & 18.9 & 44.49 & $-0.01$ & $[-0.10,\,+0.07]$ & 0.61 & 99 \\
\quad \method, 256 near tokens & 27.8 & 44.49 & $-0.01$ & $[-0.07,\,+0.05]$ & 0.75 & 99 \\
\quad \method, 1 chunk & 12.2 & 44.53 & $+0.03$ & $[-0.13,\,+0.18]$ & 0.79 & 97 \\
\quad exact, 10 loops & 31.2 & 44.37 & $-0.13$ & $[-0.26,\,-0.00]$ & 0.048 & 98 \\
\quad StreamingLLM & 23.4 & 36.05 & $-8.45$ & $[-9.07,\,-7.83]$ & $5\times10^{-140}$ & 64 \\
\hline
\multicolumn{7}{l}{\emph{Huginn-0125, LongBench: 2,174 examples, exact attention 22.11}} \\*
\quad frozen reuse & 11.1 & 20.33 & $-1.77$ & $[-2.34,\,-1.23]$ & $1\times10^{-23}$ & 29 \\
\quad \method & 15.7 & 21.94 & $-0.16$ & $[-0.41,\,+0.07]$ & 0.50 & 73 \\
\quad \method, no top chunk & 15.0 & 21.98 & $-0.13$ & $[-0.38,\,+0.11]$ & 0.65 & 68 \\
\quad \method, 256 near tokens & 20.7 & 22.06 & $-0.05$ & $[-0.24,\,+0.14]$ & 0.44 & 78 \\
\quad \method, 1 chunk & 11.1 & 21.51 & $-0.59$ & $[-0.96,\,-0.22]$ & $1\times10^{-5}$ & 51 \\
\quad exact, 10 loops & 31.2 & 21.76 & $-0.35$ & $[-0.67,\,-0.02]$ & 0.048 & 49 \\
\quad StreamingLLM & 19.0 & 16.37 & $-5.74$ & $[-6.59,\,-4.89]$ & $7\times10^{-53}$ & 24 \\
\quad FlashLoop & 50.1 & 22.14 & $+0.04$ & $[-0.09,\,+0.19]$ & 0.72 & 80 \\
\quad FlashLoop, 20\% & 30.0 & 22.09 & $-0.02$ & $[-0.25,\,+0.23]$ & 0.48 & 66 \\
\quad WISE & 52.4 & 22.32 & $+0.21$ & $[-0.09,\,+0.53]$ & 0.03 & 55 \\
\hline
\multicolumn{7}{l}{\emph{Huginn-0125, RULER: 6,500 examples, exact attention 61.67}} \\*
\quad frozen reuse & 11.0 & 49.29 & $-12.38$ & $[-13.19,\,-11.57]$ & $2\times10^{-174}$ & 25 \\
\quad \method & 15.4 & 61.53 & $-0.14$ & $[-0.38,\,+0.10]$ & 0.22 & 84 \\
\quad \method, no top chunk & 14.7 & 61.44 & $-0.23$ & $[-0.48,\,+0.02]$ & 0.18 & 80 \\
\quad \method, 256 near tokens & 19.9 & 61.55 & $-0.13$ & $[-0.34,\,+0.10]$ & 0.19 & 86 \\
\quad \method, 1 chunk & 11.0 & 60.00 & $-1.68$ & $[-2.15,\,-1.17]$ & $1\times10^{-10}$ & 59 \\
\quad exact, 10 loops & 31.2 & 61.12 & $-0.55$ & $[-1.03,\,-0.05]$ & 0.048 & 56 \\
\quad StreamingLLM & 18.6 & 9.29 & $-52.39$ & $[-53.30,\,-51.49]$ & $<10^{-300}$ & 4 \\
\quad FlashLoop & 50.1 & 61.45 & $-0.23$ & $[-0.42,\,-0.05]$ & $7\times10^{-3}$ & 88 \\
\quad FlashLoop, 20\% & 30.0 & 60.99 & $-0.68$ & $[-1.00,\,-0.37]$ & $8\times10^{-6}$ & 77 \\
\quad WISE & 52.0 & 62.21 & $+0.54$ & $[+0.20,\,+0.88]$ & $7\times10^{-4}$ & 69 \\
\hline
\multicolumn{7}{l}{\emph{Huginn-0125, passkey: 500 examples, exact attention 70.40}} \\*
\quad frozen reuse & 10.9 & 69.80 & $-0.60$ & 3 / 0 & 0.25 & 84 \\
\quad \method & 15.3 & 70.40 & $+0.00$ & 0 / 0 & 1.00 & 99 \\
\quad \method, no top chunk & 14.6 & 70.40 & $+0.00$ & 0 / 0 & 1.00 & 98 \\
\quad \method, 256 near tokens & 19.8 & 70.40 & $+0.00$ & 0 / 0 & 1.00 & 97 \\
\quad \method, 1 chunk & 10.9 & 70.40 & $+0.00$ & 0 / 0 & 1.00 & 96 \\
\quad exact, 10 loops & 31.2 & 70.40 & $+0.00$ & 0 / 0 & 1.00 & 96 \\
\quad StreamingLLM & 18.5 & 2.20 & $-68.20$ & 341 / 0 & $4\times10^{-103}$ & 2 \\
\quad FlashLoop & 50.1 & 70.40 & $+0.00$ & 0 / 0 & 1.00 & 98 \\
\quad FlashLoop, 20\% & 30.0 & 70.40 & $+0.00$ & 0 / 0 & 1.00 & 97 \\
\quad WISE & 56.2 & 70.40 & $+0.00$ & 0 / 0 & 1.00 & 94 \\
\hline
\multicolumn{7}{l}{\emph{Llama-3.2, 32 loops, GSM8K: 1,319 examples, exact attention 47.84}} \\*
\quad \method & 102.9 & 48.75 & $+0.91$ & 16 / 28 & 0.10 & 72 \\
\quad frozen reuse & 18.8 & 46.47 & $-1.36$ & 56 / 38 & 0.08 & 51 \\
\hline
\multicolumn{7}{l}{\emph{Llama-3.2, 32 loops, LongBench: 2,174 examples, exact attention 14.78}} \\*
\quad \method & 29.9 & 14.80 & $+0.02$ & $[-0.12,\,+0.17]$ & 0.66 & 57 \\
\quad frozen reuse & 11.2 & 14.77 & $-0.01$ & $[-0.22,\,+0.21]$ & 0.83 & 38 \\
\hline
\multicolumn{7}{l}{\emph{Llama-3.2, 32 loops, RULER: 6,500 examples, exact attention 37.65}} \\*
\quad \method & 28.7 & 37.71 & $+0.07$ & $[-0.13,\,+0.27]$ & 0.82 & 61 \\
\quad frozen reuse & 11.1 & 34.88 & $-2.77$ & $[-3.22,\,-2.32]$ & $5\times10^{-37}$ & 40 \\
\quad \method, 1 chunk & 11.1 & 37.75 & $+0.10$ & $[-0.14,\,+0.35]$ & 0.28 & 57 \\
\hline
\multicolumn{7}{l}{\emph{Llama-3.2, 32 loops, passkey: 500 examples, exact attention 97.80}} \\*
\quad \method & 28.5 & 97.80 & $+0.00$ & 0 / 0 & 1.00 & 97 \\
\quad frozen reuse & 11.1 & 97.40 & $-0.40$ & 3 / 1 & 0.62 & 92 \\
\hline
\multicolumn{7}{l}{\emph{Llama-3.2, 32 loops, passkey 8K: 500 examples, exact attention 80.40}} \\*
\quad \method & 19.9 & 80.40 & $+0.00$ & 1 / 1 & 1.00 & 97 \\
\quad frozen reuse & 10.2 & 78.20 & $-2.20$ & 15 / 4 & 0.02 & 87 \\
\quad \method, 1 chunk & 10.2 & 79.20 & $-1.20$ & 6 / 0 & 0.03 & 94 \\
\quad exact, 10 loops & 31.2 & 80.20 & $-0.20$ & 2 / 1 & 1.00 & 98 \\
\hline
\multicolumn{7}{l}{\emph{OLMo-2, 4 loops, GSM8K: 1,319 examples, exact attention 38.97}} \\*
\quad \method & 73.9 & 39.88 & $+0.91$ & 29 / 41 & 0.19 & 68 \\
\quad frozen reuse & 54.9 & 39.50 & $+0.53$ & 39 / 46 & 0.52 & 59 \\
\hline
\multicolumn{7}{l}{\emph{OLMo-2, 8 loops, GSM8K: 1,319 examples, exact attention 43.29}} \\*
\quad \method & 65.0 & 43.14 & $-0.15$ & 24 / 22 & 0.88 & 72 \\
\quad frozen reuse & 43.6 & 42.99 & $-0.30$ & 32 / 28 & 0.70 & 68 \\
\hline
\multicolumn{7}{l}{\emph{OLMo-2, 16 loops, GSM8K: 1,319 examples, exact attention 44.05}} \\*
\quad \method & 49.4 & 43.97 & $-0.08$ & 22 / 21 & 1.00 & 71 \\
\quad frozen reuse & 26.6 & 43.82 & $-0.23$ & 38 / 35 & 0.82 & 61 \\
\hline
\multicolumn{7}{l}{\emph{OLMo-2, 32 loops, GSM8K: 1,319 examples, exact attention 47.69}} \\*
\quad \method & 39.2 & 48.14 & $+0.45$ & 18 / 24 & 0.44 & 70 \\
\quad frozen reuse & 18.1 & 46.40 & $-1.29$ & 51 / 34 & 0.08 & 51 \\
\hline
\multicolumn{7}{l}{\emph{Dory2.0-4B, LongBench v2 (128K context): 503 examples, exact attention 37.18}} \\*
\quad frozen reuse & 25.1 & 38.77 & $+1.59$ & 18 / 26 & 0.29 & 80 \\
\quad \method & 27.4 & 37.38 & $+0.20$ & 5 / 6 & 1.00 & 96 \\
\quad \method, no top chunk & 25.6 & 38.77 & $+1.59$ & 13 / 21 & 0.23 & 88 \\
\quad \method, 1 chunk & 25.1 & 39.17 & $+1.99$ & 14 / 24 & 0.14 & 86 \\
\quad \method, reads at loops 1, 2 & 51.6 & 36.78 & $-0.40$ & 2 / 0 & 0.50 & 98 \\
\hline
\multicolumn{7}{l}{\emph{Dory2.0-4B, GSM8K: 1,319 examples, exact attention 90.30}} \\*
\quad \method & 118.9 & 89.92 & $-0.38$ & 20 / 15 & 0.50 & 5 \\
\quad frozen reuse & 34.3 & 87.87 & $-2.43$ & 46 / 14 & $4\times10^{-5}$ & 0 \\
\end{longtable}}

Table~\ref{tab:early} lists runs with one chunk and periodic reads, the simplest form of \method.
It shows how the schedule and the weight interact.
The loss of frozen reuse depends on where its reads fall: on passkey retrieval, it is 0.6 points with reads at loops 1, 8, and 16 (Table~\ref{tab:grid}), and 34 points with reads at loops 1, 2, 3, and 19 (Figure~\ref{fig:stale}a). With one chunk, \method stays within 0.4 points at all seven schedules of the table.
With one chunk, 8 reads per token keep RULER within half a point on Huginn, and frozen reuse can lose accuracy when reads are added.
Re-reading the 2\% of distant keys with the largest attention also protects the hard tasks, with updated or with frozen weights for the rest, at the price of a selection pass and scattered reads.
The table also covers the initial hidden state of the loops, which Huginn samples at random by default and which we fix to zero in all other runs in vLLM.
With the random state, \method scores 70.0\% on passkey retrieval at three different schedules, against 70.2\% for exact attention.

{\footnotesize\setlength{\tabcolsep}{6pt}\renewcommand{\arraystretch}{1.02}
\begin{longtable}{lcccccc}
\caption{Runs with one chunk and periodic reads. The schedule $a{:}k$ runs the first $a$ loops exactly and then reads at one loop out of every $k$. The near tokens are the first 4 and the last 256. Reads: keys read, in \% of exact attention. Top $x$\% re-reads the distant keys with the largest attention at every loop, and the weight of the rest is frozen or corrected as in Equation~\ref{eq:lse1}. StreamingLLM reads everything in its first 4 loops or, in the second passkey row, in its first loop. Runs in this table and exact attention share engine and batch settings, not the prompt pass, so exact scores can differ slightly from Table~\ref{tab:grid}.}\label{tab:early}\\
\shline
method & schedule & reads (\%) & accuracy & change & interval or lost / gained & $p$ \\
\hline
\endfirsthead
\shline
method & schedule & reads (\%) & accuracy & change & interval or lost / gained & $p$ \\
\hline
\endhead
\shline
\endfoot
\multicolumn{7}{l}{\emph{Huginn-0125, GSM8K: 1,319 examples, exact attention 19.03}} \\*
\quad \method, 1 chunk & 4:16 & 46.5 & 18.88 & $-0.15$ & 18 / 16 & 0.86 \\
\quad \method, 1 chunk & 4:8 & 50.6 & 19.48 & $+0.45$ & 14 / 20 & 0.39 \\
\hline
\multicolumn{7}{l}{\emph{Huginn-0125, HotpotQA: 7,405 examples, exact attention 44.42}} \\*
\quad \method, 1 chunk & 4:16 & 28.8 & 44.42 & $+0.00$ & $[-0.13,\,+0.14]$ & 0.98 \\
\quad \method, 1 chunk & 4:8 & 34.3 & 44.46 & $+0.04$ & $[-0.09,\,+0.18]$ & 0.53 \\
\hline
\multicolumn{7}{l}{\emph{Huginn-0125, LongBench: 2,174 examples, exact attention 22.18}} \\*
\quad \method, 1 chunk & 4:16 & 24.8 & 22.15 & $-0.03$ & $[-0.37,\,+0.30]$ & 0.62 \\
\quad \method, 1 chunk & 1:16 & 16.1 & 22.06 & $-0.11$ & $[-0.54,\,+0.29]$ & 0.08 \\
\quad frozen reuse & 4:16 & 24.8 & 22.01 & $-0.17$ & $[-0.55,\,+0.20]$ & 0.32 \\
\quad frozen reuse & 1:16 & 16.1 & 21.21 & $-0.97$ & $[-1.52,\,-0.45]$ & $2\times10^{-12}$ \\
\quad StreamingLLM & -- & 19.0 & 16.55 & $-5.62$ & $[-6.50,\,-4.76]$ & $7\times10^{-48}$ \\
\quad top 10\%, frozen rest & 4:16 & 32.3 & 22.07 & $-0.11$ & $[-0.32,\,+0.09]$ & 0.53 \\
\quad top 10\%, rest dropped & 4:16 & 32.3 & 21.89 & $-0.29$ & $[-0.71,\,+0.10]$ & 0.58 \\
\quad \method, 1 chunk & 4:8 & 30.6 & 22.12 & $-0.06$ & $[-0.31,\,+0.18]$ & 0.33 \\
\hline
\multicolumn{7}{l}{\emph{Huginn-0125, passkey: 500 examples, exact attention 70.80}} \\*
\quad \method, 1 chunk & 4:4 & 38.9 & 70.80 & $+0.00$ & 0 / 0 & 1.00 \\
\quad \method, 1 chunk & 4:8 & 30.1 & 70.80 & $+0.00$ & 0 / 0 & 1.00 \\
\quad \method, 1 chunk & 4:16 & 24.3 & 71.00 & $+0.20$ & 1 / 2 & 1.00 \\
\quad \method, 1 chunk & 4:32 & 21.4 & 71.00 & $+0.20$ & 1 / 2 & 1.00 \\
\quad \method, 1 chunk & 2:16 & 18.5 & 71.00 & $+0.20$ & 1 / 2 & 1.00 \\
\quad \method, 1 chunk & 1:16 & 15.6 & 71.00 & $+0.20$ & 1 / 2 & 1.00 \\
\quad \method, 1 chunk & 1:32 & 12.7 & 70.40 & $-0.40$ & 2 / 0 & 0.50 \\
\quad frozen reuse & 4:4 & 38.9 & 67.40 & $-3.40$ & 17 / 0 & $2\times10^{-5}$ \\
\quad frozen reuse & 4:8 & 30.1 & 65.40 & $-5.40$ & 28 / 1 & $1\times10^{-7}$ \\
\quad frozen reuse & 4:16 & 24.3 & 71.00 & $+0.20$ & 1 / 2 & 1.00 \\
\quad frozen reuse & 4:32 & 21.4 & 70.80 & $+0.00$ & 2 / 2 & 1.00 \\
\quad frozen reuse & 2:16 & 18.5 & 35.80 & $-35.00$ & 175 / 0 & $4\times10^{-53}$ \\
\quad frozen reuse & 1:16 & 15.6 & 57.00 & $-13.80$ & 69 / 0 & $3\times10^{-21}$ \\
\quad frozen reuse & 1:32 & 12.7 & 70.40 & $-0.40$ & 3 / 1 & 0.62 \\
\quad StreamingLLM & -- & 18.5 & 2.40 & $-68.40$ & 342 / 0 & $2\times10^{-103}$ \\
\quad StreamingLLM & -- & 9.7 & 2.40 & $-68.40$ & 342 / 0 & $2\times10^{-103}$ \\
\quad top 5\%, frozen rest & 4:16 & 28.1 & 70.80 & $+0.00$ & 0 / 0 & 1.00 \\
\quad top 10\%, frozen rest & 4:16 & 31.9 & 70.80 & $+0.00$ & 0 / 0 & 1.00 \\
\quad top 25\%, frozen rest & 4:16 & 43.2 & 70.80 & $+0.00$ & 0 / 0 & 1.00 \\
\quad top 5\%, rest dropped & 4:16 & 28.1 & 71.00 & $+0.20$ & 1 / 2 & 1.00 \\
\quad top 10\%, rest dropped & 4:16 & 31.9 & 70.80 & $+0.00$ & 0 / 0 & 1.00 \\
\quad top 25\%, rest dropped & 4:16 & 43.2 & 70.80 & $+0.00$ & 0 / 0 & 1.00 \\
\quad top 5\%, frozen rest & 1:16 & 19.8 & 70.80 & $+0.00$ & 0 / 0 & 1.00 \\
\quad top 10\%, frozen rest & 1:16 & 24.0 & 70.80 & $+0.00$ & 0 / 0 & 1.00 \\
\quad top 5\%, rest dropped & 1:16 & 19.8 & 70.80 & $+0.00$ & 0 / 0 & 1.00 \\
\quad top 10\%, rest dropped & 1:16 & 24.0 & 71.00 & $+0.20$ & 1 / 2 & 1.00 \\
\hline
\multicolumn{7}{l}{\emph{Huginn-0125, passkey, random initial state: 500 examples, exact attention 70.20}} \\*
\quad \method, 1 chunk & 4:4 & 38.9 & 70.00 & $-0.20$ & 11 / 10 & 1.00 \\
\quad \method, 1 chunk & 4:16 & 24.3 & 70.00 & $-0.20$ & 13 / 12 & 1.00 \\
\quad \method, 1 chunk & 1:16 & 15.6 & 70.00 & $-0.20$ & 13 / 12 & 1.00 \\
\quad frozen reuse & 4:4 & 38.9 & 67.00 & $-3.20$ & 26 / 10 & 0.01 \\
\quad frozen reuse & 4:16 & 24.3 & 70.00 & $-0.20$ & 13 / 12 & 1.00 \\
\quad frozen reuse & 1:16 & 15.6 & 64.80 & $-5.40$ & 39 / 12 & $2\times10^{-4}$ \\
\hline
\multicolumn{7}{l}{\emph{Huginn-0125, RULER: 6,500 examples, exact attention 61.90}} \\*
\quad \method, 1 chunk & 4:8 & 30.2 & 61.43 & $-0.47$ & $[-0.74,\,-0.19]$ & $4\times10^{-4}$ \\
\quad \method, 1 chunk & 4:16 & 24.4 & 60.25 & $-1.64$ & $[-2.11,\,-1.18]$ & $2\times10^{-10}$ \\
\quad \method, 1 chunk & 1:16 & 15.6 & 58.61 & $-3.28$ & $[-3.85,\,-2.69]$ & $5\times10^{-26}$ \\
\quad frozen reuse & 1:16 & 15.6 & 47.37 & $-14.53$ & $[-15.38,\,-13.62]$ & $6\times10^{-183}$ \\
\quad top 10\%, frozen rest & 4:16 & 31.9 & 61.76 & $-0.13$ & $[-0.35,\,+0.08]$ & 0.14 \\
\quad top 2\%, frozen rest & 4:16 & 25.9 & 61.89 & $-0.01$ & $[-0.25,\,+0.25]$ & 0.58 \\
\quad top 2\%, frozen rest & 1:16 & 17.3 & 61.75 & $-0.15$ & $[-0.49,\,+0.21]$ & 0.68 \\
\quad top 1\%, frozen rest & 1:32 & 13.6 & 58.65 & $-3.24$ & $[-3.86,\,-2.61]$ & $6\times10^{-25}$ \\
\quad top 2\%, rest dropped & 4:16 & 25.9 & 58.28 & $-3.61$ & $[-4.11,\,-3.07]$ & $3\times10^{-42}$ \\
\quad top 5\%, corrected rest & 4:16 & 28.1 & 61.57 & $-0.33$ & $[-0.61,\,-0.04]$ & 0.01 \\
\quad top 2\%, corrected rest & 4:16 & 25.9 & 61.82 & $-0.08$ & $[-0.32,\,+0.16]$ & 0.32 \\
\quad top 2\%, corrected rest & 1:16 & 17.3 & 61.88 & $-0.02$ & $[-0.26,\,+0.23]$ & 0.62 \\
\quad top 1\%, corrected rest & 1:32 & 13.6 & 58.69 & $-3.21$ & $[-3.77,\,-2.63]$ & $1\times10^{-26}$ \\
\hline
\multicolumn{7}{l}{\emph{OLMo-2, 4 loops, GSM8K: 1,319 examples, exact attention 38.97}} \\*
\quad \method, 1 chunk & 1:4 & 69.1 & 40.33 & $+1.36$ & 18 / 36 & 0.02 \\
\quad frozen reuse & 1:4 & 69.1 & 40.03 & $+1.06$ & 31 / 45 & 0.14 \\
\hline
\multicolumn{7}{l}{\emph{OLMo-2, 8 loops, GSM8K: 1,319 examples, exact attention 43.29}} \\*
\quad \method, 1 chunk & 1:8 & 53.6 & 43.59 & $+0.30$ & 26 / 30 & 0.69 \\
\quad frozen reuse & 1:8 & 53.6 & 43.59 & $+0.30$ & 37 / 41 & 0.73 \\
\hline
\multicolumn{7}{l}{\emph{OLMo-2, 16 loops, GSM8K: 1,319 examples, exact attention 44.05}} \\*
\quad \method, 1 chunk & 1:16 & 45.9 & 43.44 & $-0.61$ & 31 / 23 & 0.34 \\
\quad frozen reuse & 1:16 & 45.9 & 43.82 & $-0.23$ & 39 / 36 & 0.82 \\
\hline
\multicolumn{7}{l}{\emph{OLMo-2, 32 loops, GSM8K: 1,319 examples, exact attention 47.69}} \\*
\quad \method, 1 chunk & 1:32 & 42.1 & 47.84 & $+0.15$ & 32 / 34 & 0.90 \\
\quad frozen reuse & 1:32 & 42.1 & 48.14 & $+0.45$ & 45 / 51 & 0.61 \\
\quad \method, 1 chunk & 4:8 & 53.6 & 48.22 & $+0.53$ & 16 / 23 & 0.34 \\
\quad frozen reuse & 4:8 & 53.6 & 47.92 & $+0.23$ & 22 / 25 & 0.77 \\
\hline
\multicolumn{7}{l}{\emph{OLMo-2, 4 loops, passkey, 1K prompts: 500 examples, exact attention 100.00}} \\*
\quad \method, 1 chunk & 1:4 & 63.0 & 100.00 & $+0.00$ & 0 / 0 & 1.00 \\
\quad frozen reuse & 1:4 & 63.0 & 100.00 & $+0.00$ & 0 / 0 & 1.00 \\
\hline
\multicolumn{7}{l}{\emph{OLMo-2, 8 loops, passkey, 1K prompts: 500 examples, exact attention 100.00}} \\*
\quad \method, 1 chunk & 1:8 & 44.5 & 100.00 & $+0.00$ & 0 / 0 & 1.00 \\
\quad frozen reuse & 1:8 & 44.5 & 100.00 & $+0.00$ & 0 / 0 & 1.00 \\
\hline
\multicolumn{7}{l}{\emph{OLMo-2, 16 loops, passkey, 1K prompts: 500 examples, exact attention 100.00}} \\*
\quad \method, 1 chunk & 1:16 & 35.3 & 100.00 & $+0.00$ & 0 / 0 & 1.00 \\
\quad frozen reuse & 1:16 & 35.3 & 100.00 & $+0.00$ & 0 / 0 & 1.00 \\
\hline
\multicolumn{7}{l}{\emph{OLMo-2, 32 loops, passkey, 1K prompts: 500 examples, exact attention 100.00}} \\*
\quad \method, 1 chunk & 1:32 & 30.6 & 100.00 & $+0.00$ & 0 / 0 & 1.00 \\
\quad frozen reuse & 1:32 & 30.6 & 100.00 & $+0.00$ & 0 / 0 & 1.00 \\
\hline
\multicolumn{7}{l}{\emph{Llama-3.2, 32 loops, GSM8K: 1,319 examples, exact attention 47.84}} \\*
\quad \method, 1 chunk & 4:8 & 53.6 & 48.29 & $+0.45$ & 21 / 27 & 0.47 \\
\quad frozen reuse & 4:8 & 53.6 & 48.52 & $+0.68$ & 23 / 32 & 0.28 \\
\quad \method, 1 chunk & 4:16 & 49.7 & 47.54 & $-0.30$ & 26 / 22 & 0.67 \\
\quad \method, 1 chunk & 1:32 & 42.0 & 48.22 & $+0.38$ & 36 / 41 & 0.65 \\
\quad frozen reuse & 1:32 & 42.0 & 47.99 & $+0.15$ & 58 / 60 & 0.93 \\
\hline
\multicolumn{7}{l}{\emph{Llama-3.2, 32 loops, passkey: 500 examples, exact attention 97.80}} \\*
\quad \method, 1 chunk & 4:8 & 30.1 & 97.80 & $+0.00$ & 0 / 0 & 1.00 \\
\quad frozen reuse & 4:8 & 30.1 & 97.00 & $-0.80$ & 4 / 0 & 0.12 \\
\quad \method, 1 chunk & 4:16 & 24.3 & 97.80 & $+0.00$ & 0 / 0 & 1.00 \\
\quad \method, 1 chunk & 1:32 & 12.7 & 97.80 & $+0.00$ & 0 / 0 & 1.00 \\
\quad frozen reuse & 1:32 & 12.7 & 97.00 & $-0.80$ & 5 / 1 & 0.22 \\
\hline
\multicolumn{7}{l}{\emph{Llama-3.2, 32 loops, LongBench: 2,174 examples, exact attention 14.78}} \\*
\quad \method, 1 chunk & 4:8 & 30.6 & 14.87 & $+0.09$ & $[-0.07,\,+0.25]$ & 0.07 \\
\quad frozen reuse & 4:8 & 30.6 & 14.75 & $-0.03$ & $[-0.17,\,+0.11]$ & 0.97 \\
\quad \method, 1 chunk & 4:16 & 24.8 & 14.80 & $+0.02$ & $[-0.12,\,+0.15]$ & 0.91 \\
\quad \method, 1 chunk & 1:32 & 13.2 & 14.87 & $+0.09$ & $[-0.11,\,+0.31]$ & 0.26 \\
\quad frozen reuse & 1:32 & 13.2 & 14.70 & $-0.08$ & $[-0.35,\,+0.21]$ & 0.15 \\
\hline
\multicolumn{7}{l}{\emph{Llama-3.2, 32 loops, RULER: 6,500 examples, exact attention 37.65}} \\*
\quad \method, 1 chunk & 4:8 & 30.2 & 37.64 & $-0.00$ & $[-0.24,\,+0.24]$ & 0.99 \\
\quad frozen reuse & 4:8 & 30.2 & 36.38 & $-1.27$ & $[-1.60,\,-0.93]$ & $6\times10^{-15}$ \\
\quad \method, 1 chunk & 4:16 & 24.4 & 37.65 & $+0.00$ & $[-0.23,\,+0.22]$ & 0.83 \\
\quad \method, 1 chunk & 1:16 & 15.7 & 37.51 & $-0.14$ & $[-0.39,\,+0.13]$ & 0.39 \\
\quad \method, 1 chunk & 1:32 & 12.7 & 36.19 & $-1.46$ & $[-1.85,\,-1.07]$ & $1\times10^{-13}$ \\
\quad frozen reuse & 4:16 & 24.4 & 36.57 & $-1.08$ & $[-1.43,\,-0.74]$ & $1\times10^{-11}$ \\
\quad frozen reuse & 1:16 & 15.7 & 34.89 & $-2.76$ & $[-3.23,\,-2.32]$ & $3\times10^{-37}$ \\
\quad frozen reuse & 1:32 & 12.7 & 35.10 & $-2.55$ & $[-3.07,\,-2.04]$ & $4\times10^{-24}$ \\
\quad StreamingLLM & -- & 18.6 & 8.53 & $-29.12$ & $[-29.89,\,-28.34]$ & $<10^{-300}$ \\
\quad top 10\%, frozen rest & 4:16 & 31.9 & 37.68 & $+0.03$ & $[-0.17,\,+0.22]$ & 0.88 \\
\quad top 10\%, rest dropped & 4:16 & 31.9 & 36.87 & $-0.78$ & $[-1.11,\,-0.44]$ & $5\times10^{-6}$ \\
\quad top 2\%, frozen rest & 1:32 & 14.5 & 37.37 & $-0.27$ & $[-0.56,\,+0.00]$ & 0.053 \\
\quad top 2\%, corrected rest & 1:32 & 14.5 & 37.57 & $-0.07$ & $[-0.33,\,+0.18]$ & 0.21 \\
\hline
\multicolumn{7}{l}{\emph{Dory2.0-4B, LongBench v2 (32K context): 503 examples, exact attention 35.39}} \\*
\quad \method, 1 chunk & 0:4 & 25.6 & 35.79 & $+0.40$ & 5 / 7 & 0.77 \\
\quad \method, 1 chunk & 1:4 & 50.4 & 35.19 & $-0.20$ & 4 / 3 & 1.00 \\
\quad frozen reuse & 1:4 & 50.4 & 36.38 & $+0.99$ & 3 / 8 & 0.23 \\
\hline
\multicolumn{7}{l}{\emph{Dory2.0-4B, GSM8K: 1,319 examples, exact attention 90.30}} \\*
\quad \method, 1 chunk & 0:4 & 59.0 & 89.39 & $-0.91$ & 27 / 15 & 0.09 \\
\quad \method, 1 chunk & 1:4 & 72.7 & 90.37 & $+0.08$ & 16 / 17 & 1.00 \\
\quad frozen reuse & 0:4 & 59.0 & 88.25 & $-2.05$ & 37 / 10 & $1\times10^{-4}$ \\
\quad frozen reuse & 1:4 & 72.7 & 89.23 & $-1.06$ & 30 / 16 & 0.054 \\
\end{longtable}}

\end{document}